\documentclass[aps,pra,amsmath,amsfonts,amssymb,twocolumn,superscriptaddress,showpacs]{revtex4-1}
\usepackage{amssymb,amsmath,amsfonts}
\usepackage{graphicx,psfrag,color}
\usepackage{dcolumn}
\usepackage{bbm}
\usepackage{mathbbol}
\usepackage{braket}
\usepackage[normalem]{ulem}
\usepackage{xcolor}
\usepackage{cancel}
\usepackage{hyperref}
\hypersetup{
  colorlinks=true,
  linkcolor=blue,
  citecolor=blue,
  urlcolor=blue
}

\newcommand*{\balancecolsandclearpage}{%
  \close@column@grid
  \clearpage
  \twocolumngrid
}

\begin{document}
\flushbottom

\title{Edge-mediated quantum state transfer in Su--Schrieffer--Heeger chains:\\
Resonance, scalability, and disorder compensation}

\author{João V. Cordeiro}
\affiliation{Departamento de F\'isica, Universidade do Estado de Santa Catarina, 89219-710, Joinville, SC, Brazil}

\author{Rafael Vieira}
\affiliation{Departamento de F\'isica, Universidade do Estado de Santa Catarina, 89219-710, Joinville, SC, Brazil}

\author{Patrick J. de L. Barbosa}
\affiliation{Departamento de F\'isica, Universidade do Estado de Santa Catarina, 89219-710, Joinville, SC, Brazil}

\author{Edgard P. M. Amorim}
\email{edgard.amorim@udesc.br} 
\affiliation{Departamento de F\'isica, Universidade do Estado de Santa Catarina, 89219-710, Joinville, SC, Brazil}

\date{\today}

\begin{abstract}

We investigate autonomous quantum state transfer between two external qubits coupled to a finite Su--Schrieffer--Heeger channel. From the exact finite-size spectrum, we derive an effective four-state Hamiltonian and establish conditions for perfect and pretty good state transfer. The fundamental resonance realizes a four-site perfect-state-transfer chain in the projected subspace. Along this resonance, an asymptotically length-independent transfer time at fixed dimerization requires exponentially increasing internal couplings. At fixed channel length, we derive an asymptotic upper bound of order $O(v^{-2-4/N})$ on the full-chain infidelity, where $N$ is the number of internal sites and $v=J_v/J_0$ is the ratio of the strong internal coupling to the reference external coupling. Reflection-correlated bond disorder can enhance fluctuations of the edge-mode splitting and degrade transfer more strongly than independent disorder despite edge-subspace stability. A realization-dependent static calibration of the external couplings restores the effective resonance without modifying internal bonds. For representative ensembles with $5$\% internal-bond disorder, unconstrained calibration reduces mean population-transfer infidelity by more than three orders of magnitude relative to retiming alone, yielding ensemble-averaged qubit fidelities exceeding $0.999996$ with a fixed phase correction determined solely by channel length. We quantify control requirements and sensitivity to calibration errors, distinguishing active static compensation from passive topological protection.

\end{abstract}


\maketitle

\section{Introduction}\label{sec.1}

Quantum state transfer (QST) is a fundamental task in quantum information processing, with applications in quantum communication and the interconnection of distant quantum devices \cite{kimble2008the,nielsen2010quantum}. Strategies for manipulating and transferring quantum information include quantum teleportation \cite{bennett1993teleporting}, entanglement concentration \cite{bennett1996concentrating}, and state transfer between distant nodes \cite{cirac1997quantum,bose2003quantum,bennett2000quantum}. In this context, developing quantum communication channels that combine high transfer fidelities, short evolution times, and robustness against imperfections remains a central challenge.

Spin chains provide a natural framework for coherent quantum information transport. Their dynamics in the single-excitation subspace can be described in terms of continuous-time quantum walks \cite{farhi1998quantum}. Bose showed that natural spin-chain evolution can transfer quantum information without time-dependent control \cite{bose2003quantum}. Perfect state transfer (PST) can be achieved by engineering the couplings and hence the energy spectrum \cite{christandl2004perfect,christandl2005perfect,karbach2005spin,vinet2012construct}. Pretty good state transfer (PGST), in which fidelities approach unity arbitrarily closely, is also associated with spectral and number-theoretic properties \cite{godsil2012number,vinet2012almost}.

Alternatives to fully engineered chains include controlling boundary couplings \cite{wojcik2005unmodulated,banchi2010optimal,apollaro2012fidelity}, exploiting localized boundary states \cite{bruderer2012exploiting}, and applying local magnetic fields \cite{lorenzo2013quantum}. These approaches have been extended to entanglement transport \cite{subrahmanyam2004entanglement,lorenz2014transferring}, two-qubit transfer \cite{lorenzo2015transfer,vieira2018almost}, and multipartite entangled states \cite{vieira2020almost}. Studies of disorder and noise \cite{petrosyan2010state,zwick2011robustness,zwick2012spin,vieira2019robust} reveal trade-offs among fidelity, transfer time, robustness, and the extent of coupling control \cite{zwick2012spin}. These trade-offs motivate strategies for mitigating the effects of disorder through Hamiltonian optimization and boundary encoding and decoding \cite{keele2022combating}, as well as compensation protocols relying on a limited number of controllable parameters.

Dimerized spin chains provide a particularly interesting platform for investigating these questions because their spectral and localization properties can be controlled through alternating coupling strengths. An $XX$ spin chain with alternating nearest-neighbor couplings is equivalent, within the single-excitation subspace, to the Su--Schrieffer--Heeger (SSH) model of polyacetylene \cite{su1979solitons,su1980soliton}. Its bipartite structure and chiral symmetry underlie distinct topological phases and localized edge modes for suitable boundary terminations \cite{ryu2002topological,sirker2014boundary}. Dimerized chains were employed by Huo et al.~\cite{huo2008peierls} to mediate effective interactions between distant quantum states; related studies exploited topological networks \cite{lang2017topological} and localized boundary states in imperfect spin chains \cite{bruderer2012exploiting}.

The interplay between topology, localization, and coherent dynamics has motivated several strategies for improving the speed and robustness of quantum state transfer. Topological edge states have been exploited in superconducting qubit chains \cite{mei2018robust}, and time-dependent protocols and shortcuts to adiabaticity can accelerate transfer \cite{dangelis2020fast,palaiodimopoulos2021fast}. Periodic boundary-coupling modulation can also enhance transfer through Parrondo-type coherent interference \cite{vieira2026parrondo}. Other developments include arbitrary multipartite entangled-state transfer \cite{wang2022arbitrary}, Gaussian-state transfer beyond the single-excitation approximation \cite{hao2025topological}, and resonant adiabatic passage \cite{li2025topological}. Related studies address two-photon dynamics in photonic lattices \cite{klauck2021photonic}, electrical-circuit realizations of localized modes \cite{english2026topologically}, and entanglement generation via topological defects \cite{estarellas2017robust}.

Despite these developments, the existence of topological edge modes does not necessarily ensure efficient quantum state transfer. In finite SSH chains, their hybridization energy depends strongly on channel length and dimerization \cite{sirker2014boundary,coutant2020robustness}. Stronger dimerization enhances localization but suppresses the overlap between opposite edge modes, potentially leading to long transfer times. Topological domain walls have been proposed to overcome this limitation \cite{zurita2023fast}, while studies of dimerized transmon qubit chains \cite{serra2025perfect} and anisotropic Heisenberg-SSH chains \cite{moragues2026anisotropic} further highlight the interplay between topology, fidelity, and transfer time. Recent experiments on finite SSH chains coupled to external ports have also demonstrated short, length-independent group delays mediated by topological edge states \cite{chang2026short}, although scattering delays and coherent quantum state transfer times characterize distinct physical processes.

A related issue concerns the robustness of the transfer dynamics against disorder. Chiral-symmetry-preserving disorder can modify the edge-mode splitting and effective boundary couplings without substantially deforming the edge subspace, compromising the spectral conditions for high-fidelity transfer. Spatial correlations can enhance robustness in driven SSH protocols with next-to-nearest-neighbor interactions \cite{dangelis2020fast}. Whether such correlations benefit autonomous resonant transfer, and whether detuning can be compensated without modifying the internal bonds, remain the questions addressed here.

Here we derive an effective four-state Hamiltonian from the finite-size spectrum of an SSH channel weakly coupled to two external qubits. We establish PST and PGST conditions under autonomous evolution, identify the fundamental resonance with the four-site Christandl coupling configuration \cite{christandl2004perfect,christandl2005perfect}, and compare effective and full-chain dynamics. We characterize the coupling costs, timing tolerance, and projection-error bound along this resonance. We then examine how independent and reflection-correlated static disorder affect resonant transfer and derive a realization-dependent calibration of the external couplings, including its control requirements, phase stability, and sensitivity to calibration errors.

The paper is structured as follows. Section~\ref{sec:model} introduces the model and fidelities; Sec.~\ref{sec:Edge-mediatedQST} develops the effective dynamics, optimization, and scalability; Sec.~\ref{sec:disorder} examines disorder and static calibration; and Sec.~\ref{sec:conclusions} presents the conclusions. Appendices~\ref{app:ssh_spectrum}--\ref{app:calibration_errors} provide the spectral, dynamical, and perturbative derivations.

\section{Theoretical model} \label{sec:model}

We introduce the spin-chain model underlying our quantum communication protocol and establish the framework for characterizing its transfer dynamics. Particular attention is given to the distinction between excitation-transfer fidelity and the fidelity of an arbitrary input qubit.

\subsection{Dimerized spin chain}

We consider an open chain of $N+2$ spin-$1/2$ particles with nearest-neighbor $XX$ interactions. The two external spins, located at sites $A$ and $B$, represent the sender (Alice) and the receiver (Bob), respectively, while the $N$ internal spins constitute the communication channel. The total Hamiltonian is
\begin{equation}
    \hat{H}=\hat{H}_0+\hat{V},
    \label{eq:qst_total}
\end{equation}
where
\begin{equation}
    \hat{H}_0=\sum_{j=1}^{N-1}J_{j,j+1}
    \left(\sigma_j^+\sigma_{j+1}^-
    +\sigma_j^-\sigma_{j+1}^+\right)
    \label{eq:qst_channel_spin}
\end{equation}
describes the internal chain, and
\begin{equation}
    \hat{V}=J_0\left(\sigma_A^+\sigma_1^-+\sigma_A^-\sigma_1^++\sigma_N^+\sigma_B^-+\sigma_N^-\sigma_B^+\right)
    \label{eq:qst_boundary_spin}
\end{equation}
accounts for the coupling of the external spins to the channel. Here, $\sigma_j^\pm=(\sigma_j^x\pm i\sigma_j^y)/2$ are the spin raising and lowering operators, and all coupling strengths are taken to be real and positive. The internal couplings alternate according to $J_{j,j+1}=J_w$ for odd $j$ and $J_{j,j+1}=J_v$ for even $j$. We take $N\geq4$ to be even, so that both types
of internal bonds are present, the channel is reflection symmetric, and both ends terminate in bonds of strength $J_w$.

\begin{figure}[ht!]
    \centering
    \includegraphics[width=\columnwidth]{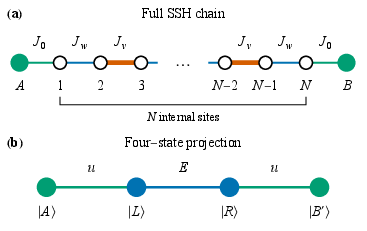}
    \caption{(a) Schematic of the full quantum communication system, consisting of an SSH channel with an even number $N$ of internal sites and two external qubits, $A$ (Alice) and $B$ (Bob). The intracell and intercell couplings are $J_w$ and $J_v$, respectively, with $0<J_w<J_v$, and both external qubits are coupled to the channel with strength $J_0$. (b) Four-state projection onto the external states and the left- and right-localized channel states $\ket{L}$ and $\ket{R}$. The effective boundary coupling is $u=J_0 b$, where $b$ is the magnitude of the edge-state amplitude at either channel boundary, and $E$ is the coupling between the localized states (half the edge-mode energy splitting). The rephased receiver state $\ket{B'}=(-1)^{N/2-1}\ket{B}$ makes both effective boundary couplings positive without changing the receiver population. The projection is not an exact reduction of the full dynamics. Bond widths are schematic and do not specify numerical coupling ratios.}
    \label{Fig1}
\end{figure}

The Hamiltonian conserves the total excitation number. Let $\ket{\mathbf{0}}$ denote the state with all spins in the local state $\ket{0}$, and let $\ket{j}$ denote the state with a single excitation at site $j$ and all other spins in $\ket{0}$. In the single-excitation subspace, the ordered basis is $\{\ket{A},\ket{1},\ldots,\ket{N},\ket{B}\}$. In the following, we use hats to denote operators and omit them when referring explicitly to their matrix representations. In this subspace, the channel Hamiltonian reduces to the Su--Schrieffer--Heeger (SSH) Hamiltonian,
\begin{equation}
\begin{aligned}
    \hat{H}_0={}&J_w\sum_{j=1}^{N/2}
    \left(\ket{2j-1}\bra{2j}+\mathrm{h.c.}\right)\\
    &+J_v\sum_{j=1}^{N/2-1}
    \left(\ket{2j}\bra{2j+1}+\mathrm{h.c.}\right),
    \label{eq:qst_ssh}
\end{aligned}
\end{equation}
while the boundary coupling is given by
\begin{equation}
    \hat{V}=J_0\left(\ket{A}\bra{1}
    +\ket{B}\bra{N}+\mathrm{h.c.}\right).
    \label{eq:qst_boundary}
\end{equation}
The full communication system is illustrated in Fig.~\ref{Fig1}(a). The main focus of this work is the weak-boundary-coupling regime $J_0\ll J_w<J_v$, in which the isolated channel can support a pair of low-energy edge modes for sufficiently strong dimerization. The conditions for their existence and for the validity of a reduced description of the transfer dynamics are discussed in Sec.~\ref{sec:Edge-mediatedQST}.

\subsection{Transfer dynamics and fidelity}

Alice initially prepares an arbitrary pure single-qubit state $\ket{\chi}=\alpha\ket{0}+\beta\ket{1}$, with $|\alpha|^2+|\beta|^2=1$, while the remaining spins are initialized in $\ket{0}$. The initial state of the full system is therefore
\begin{equation}
    \ket{\Psi(0)}=\alpha\ket{\mathbf{0}}+\beta\ket{A}.
    \label{eq:qst_initial}
\end{equation}
Because the zero- and single-excitation sectors evolve independently and $\hat{H}\ket{\mathbf{0}}=0$ for the Hamiltonian in Eq.~\eqref{eq:qst_total}, the state at time $t$ can be written as
\begin{equation}
    \ket{\Psi(t)}=\alpha\ket{\mathbf{0}}
    +\beta\ket{\psi(t)},
    \label{eq:qst_state}
\end{equation}
where
\begin{equation}
    \ket{\psi(t)}=\hat{U}(t)\ket{A},\qquad
    \hat{U}(t)=\exp\left(-\frac{i\hat{H}t}{\hbar}\right).
    \label{eq:qst_evolution}
\end{equation}
Within the single-excitation subspace, $\ket{\psi(t)}=\sum_j c_j(t)\ket{j}$, where the sum runs over all $N+2$ sites and $\sum_j|c_j(t)|^2=1$. The transfer amplitude from Alice to Bob is
\begin{equation}
    f(t)=\bra{B}\hat{U}(t)\ket{A},
    \label{eq:qst_amplitude}
\end{equation}
and the excitation-transfer fidelity is defined as
\begin{equation}
    F_B(t)=|f(t)|^2.
    \label{eq:qst_population}
\end{equation}
Perfect transfer of a single excitation occurs when $F_B(t)=1$.

To characterize the transfer of an arbitrary qubit, we trace out all spins except Bob. In the local basis $\{\ket{0},\ket{1}\}$, the resulting reduced density matrix is
\begin{equation}
    \rho_B(t)=\begin{pmatrix}
    1-|\beta|^2|f(t)|^2 & \alpha\beta^* f^*(t)\\
    \alpha^*\beta f(t) & |\beta|^2|f(t)|^2
    \end{pmatrix}.
    \label{eq:qst_density}
\end{equation}
If the phase of $f(t)$ is known, it can be compensated by a local phase gate at the receiving site, independently of the state encoded by Alice. More generally, let $\hat{R}_B(\phi)=\ket{0}\bra{0}+e^{-i\phi}\ket{1}\bra{1}$ denote a prescribed phase correction. The fidelity averaged uniformly over the Bloch sphere of pure input states is then
\begin{equation}
    \overline{\mathcal{F}}_{\phi}(t)=\frac{1}{2}
    +\frac{|f(t)|^2}{6}
    +\frac{\mathrm{Re}[e^{-i\phi}f(t)]}{3}.
    \label{eq:qst_average_fixed}
\end{equation}
For a known transfer amplitude, choosing $\phi=\arg f(t)$ maximizes this quantity and yields \cite{bose2003quantum}
\begin{equation}
    \overline{\mathcal{F}}(t)=\frac{1}{2}
    +\frac{\sqrt{F_B(t)}}{3}+\frac{F_B(t)}{6}.
    \label{eq:qst_average}
\end{equation}
Furthermore, after optimal phase correction, the fidelity for an individual input qubit can be written as $\mathcal{F}(z,t)=1-(1-|f(t)|)^2z-2|f(t)|(1-|f(t)|)z^2$, where $z=|\beta|^2$. This expression is nonincreasing in $z$, so that the worst-case input-state fidelity is $\mathcal{F}_{\rm worst}(t)=|f(t)|^2=F_B(t)$, attained for the fully excited input state $\ket{1}$. Since $\overline{\mathcal{F}}(t)$ is a strictly increasing function of $F_B(t)$, maximizing the excitation-transfer fidelity is equivalent to maximizing the phase-corrected average qubit fidelity in the ideal system. In the presence of unknown perturbations, however, the transfer phase may vary between realizations, in which case the excitation-transfer fidelity alone does not fully characterize the quality of quantum communication. We return to this distinction in the analysis of disorder.

\section{Edge-mediated quantum state transfer}\label{sec:Edge-mediatedQST}

We develop an effective description of quantum state transfer mediated by the edge modes of a finite SSH channel. Starting from its exact spectral properties, we establish the conditions for resonant transfer and investigate the accuracy, optimization, scalability, and temporal sensitivity of the resulting transfer protocol.

\subsection{Finite SSH chain and edge modes}\label{sec:ssh_edge_modes}

To identify the energy scales governing the transfer dynamics, we first consider the isolated SSH channel described by Eq.~\eqref{eq:qst_ssh}. We write $N=2M$ and introduce the sublattice basis states $\ket{\mathsf{a}_j}=\ket{2j-1}$ and $\ket{\mathsf{b}_j}=\ket{2j}$, with $j=1,\ldots,M$. By ordering the basis by sublattice, we obtain the channel Hamiltonian in the block form
\begin{equation}
    H_0=
    \begin{pmatrix}
        0&T\\
        T^\dagger&0
    \end{pmatrix},
    \label{eq:ssh_block}
\end{equation}
where $T_{jk}=J_w\delta_{jk}+J_v\delta_{j,k+1}$. The chiral symmetry of $H_0$ implies that its nonzero eigenvalues occur in pairs of opposite sign \cite{asboth2016short}.

\begin{figure*}[t]
    \centering
    \includegraphics[width=\textwidth]{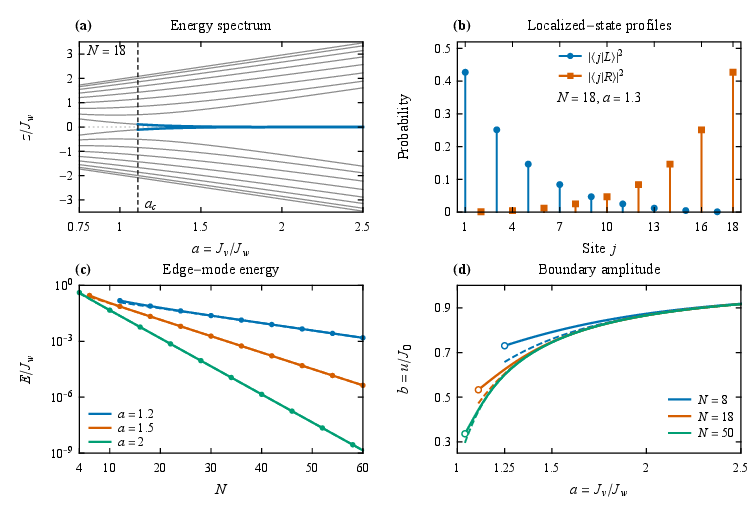}
    \caption{Finite-size properties of the isolated SSH channel. (a) Energy spectrum $z/J_w$ for $N=18$ as a function of the dimerization parameter $a=J_v/J_w$. The vertical dashed line marks the finite-size threshold $a_c=1+2/N$; the two blue branches identify the edge-mode pair for $a>a_c$. (b) Site-resolved probability weights $|\braket{j|L}|^2$ and $|\braket{j|R}|^2$ for $N=18$ and $a=1.3$, showing that the two localized states have support on opposite sublattices. (c) Positive edge-mode energy $E/J_w$ as a function of the even channel length $N$ for fixed $a=1.2$, $1.5$, and $2$. Only lengths satisfying $a>1+2/N$ are included. (d) Boundary amplitude $b=u/J_0$ as a function of $a$ for $N=8$, $18$, and $50$. Open circles indicate the limiting values at $a=a_c$, where the hyperbolic root reaches zero. In (c) and (d), solid curves represent the exact finite-size solution and dashed curves the asymptotic expressions in Eqs.~\eqref{eq:ssh_edge_energy_asymptotic} and \eqref{eq:ssh_boundary_asymptotic}, respectively. Lines connecting the discrete channel lengths in (c) are guides to the eye.}
    \label{Fig2}
\end{figure*}

The finite-channel spectral equation and the corresponding bulk dispersion are derived in Appendix~\ref{app:ssh_spectrum}. For a channel terminated by weak bonds, define $a=J_v/J_w>1$. The edge-mode solution corresponds to a complex wave number $k=\pi+i\eta$, with $\eta>0$. The finite-chain quantization condition then becomes
\begin{equation}
    a=\frac{\sinh[(M+1)\eta]}{\sinh(M\eta)}.
    \label{eq:ssh_hyperbolic_quantization}
\end{equation}
The right-hand side of Eq.~\eqref{eq:ssh_hyperbolic_quantization} increases strictly from $(M+1)/M$ to infinity as $\eta$ increases from zero to infinity. Consequently, a unique positive solution exists if and only if
\begin{equation}
    a>\frac{M+1}{M}=1+\frac{2}{N},
    \label{eq:ssh_edge_threshold}
\end{equation}
in agreement with the finite-size condition for the emergence of SSH edge modes \cite{sirker2014boundary,coutant2020robustness}. At equality, the complex wave number reaches $k=\pi$ and no strictly positive $\eta$ exists. Thus, the condition $a>1$ alone is insufficient to ensure the existence of hyperbolic edge-mode solutions in a finite channel. The spectrum for $N=18$ in Fig.~\ref{Fig2}(a) illustrates the emergence of the isolated pair of edge-mode branches beyond this finite-size threshold.

The corresponding eigenenergies are $\pm E$, where
\begin{equation}
    E=\sqrt{J_w^2+J_v^2-2J_wJ_v\cosh\eta}.
    \label{eq:ssh_edge_energy_dispersion}
\end{equation}
Using Eq.~\eqref{eq:ssh_hyperbolic_quantization}, this expression can be rewritten exactly as
\begin{equation}
    E=J_w\frac{\sinh\eta}{\sinh(M\eta)}.
    \label{eq:ssh_edge_energy_exact}
\end{equation}
The latter form avoids the subtraction of nearly equal quantities when the energy splitting $2E$ becomes exponentially small.

To describe the spatial structure of the edge modes, it is convenient to introduce the normalization factor
\begin{equation}
    \mathcal{N}_\eta=
    \left[
    \sum_{j=1}^{M}\sinh^2(j\eta)
    \right]^{-1/2}.
    \label{eq:ssh_edge_norm}
\end{equation}
The normalized states localized predominantly near the left and right ends of the channel can then be written as
\begin{equation}
\begin{aligned}
    \ket{L}={}&\mathcal{N}_\eta
    \sum_{j=1}^{M}(-1)^{j-1}
    \sinh[(M+1-j)\eta]\ket{2j-1},\\
    \ket{R}={}&\mathcal{N}_\eta
    \sum_{j=1}^{M}(-1)^{j-1}
    \sinh(j\eta)\ket{2j}.
\end{aligned}
    \label{eq:ssh_localized_states}
\end{equation}
These states are orthogonal because they have support on distinct sublattices. The site-resolved weights in Fig.~\ref{Fig2}(b) illustrate this complementary sublattice support and the spatial localization at opposite ends of the channel. With the phase convention in Eq.~\eqref{eq:ssh_localized_states}, they satisfy $H_0\ket{L}=E\ket{R}$ and $H_0\ket{R}=E\ket{L}$. The corresponding energy eigenstates are therefore
\begin{equation}
    \ket{\psi_\pm}=
    \frac{\ket{L}\pm\ket{R}}{\sqrt{2}},
    \qquad
    H_0\ket{\psi_\pm}=\pm E\ket{\psi_\pm}.
    \label{eq:ssh_edge_eigenstates}
\end{equation}
In particular, the two localized states have equal boundary probability weights, $|\braket{1|L}|^2=|\braket{N|R}|^2$. The magnitude of the matrix element coupling either external qubit to its adjacent localized state is thus
\begin{equation}
    u=J_0
    \frac{\sinh(M\eta)}
    {\sqrt{\sum_{j=1}^{M}\sinh^2(j\eta)}}.
    \label{eq:ssh_boundary_exact}
\end{equation}
Here, both $E$ and $u$ are obtained from the exact finite-size edge-mode solution of the isolated channel. Their use in a projected description does not, by itself, guarantee that coupling to the remaining eigenstates can be neglected.

For fixed $a>1$ and sufficiently large $M$, the solution of Eq.~\eqref{eq:ssh_hyperbolic_quantization} approaches $\eta=\ln a$. With $r=J_w/J_v=a^{-1}$, the localized-state amplitudes decay approximately as $r^{j-1}$ away from the corresponding boundary. The asymptotic localization length, measured in units of the unit-cell spacing, is $\xi=1/\ln a$. In this regime, Eqs.~\eqref{eq:ssh_edge_energy_exact} and \eqref{eq:ssh_boundary_exact} admit the approximations
\begin{equation}
    E_{\mathrm{as}}=J_w(1-r^2)r^{M-1},
    \label{eq:ssh_edge_energy_asymptotic}
\end{equation}
\begin{equation}
    u_{\mathrm{as}}=J_0
    \sqrt{\frac{1-r^2}{1-r^{2M}}},
    \label{eq:ssh_boundary_asymptotic}
\end{equation}
where the latter expression follows from normalizing the approximate geometric edge-state profile over the finite channel. The finite normalization factor does not account for all finite-size corrections to the exact hyperbolic profile. Figures~\ref{Fig2}(c) and \ref{Fig2}(d) compare the exact expressions with these approximations for the edge-mode energy and the boundary amplitude $b=u/J_0$, respectively. The discrepancies are most pronounced near the finite-size threshold. In Fig.~\ref{Fig2}(d), the limiting boundary amplitude at $a=1+2/N$ follows from $\sinh(j\eta)\simeq j\eta$ and is $b_c=\sqrt{6M/[(M+1)(2M+1)]}$.

Equations~\eqref{eq:ssh_edge_energy_asymptotic} and \eqref{eq:ssh_boundary_asymptotic} reveal two contrasting effects of dimerization: the hybridization energy $E$ decreases exponentially with the channel length at fixed $r<1$, whereas the boundary coupling $u$ approaches the nonzero limit $J_0\sqrt{1-r^2}$. Their ratio can consequently vary over several orders of magnitude as the channel length or the dimerization is changed. This competition between the two energy scales provides the basis for the effective description developed in the following subsection.

\subsection{Effective four-state Hamiltonian}\label{sec:effective_hamiltonian}

Low-dimensional descriptions based on localized boundary modes have also been employed to study emitter--edge-state hybridization in finite SSH systems \cite{kvande2023finite} and driven state transfer in Rice--Mele chains \cite{wang2026boundary}. Here we retain both external qubit states and both localized states of the isolated SSH channel to describe autonomous resonant transfer. The two external states and the localized states in Eq.~\eqref{eq:ssh_localized_states} define a four-dimensional subspace of the single-excitation Hilbert space. Let $P$ denote the orthogonal projector onto this subspace,
\begin{equation}
    P=\ket{A}\bra{A}+\ket{L}\bra{L}
      +\ket{R}\bra{R}+\ket{B}\bra{B},
    \label{eq:eff_projector}
\end{equation}
and let $Q=I-P$. Since the localized states have support on opposite sublattices, the only nonzero matrix elements of the boundary interaction within the retained subspace are those connecting $\ket{A}$ to $\ket{L}$ and $\ket{R}$ to $\ket{B}$, together with their Hermitian conjugates. With the phase convention of Eq.~\eqref{eq:ssh_localized_states}, these matrix elements are $u$ and $su$, respectively, where $s=(-1)^{M-1}$. Upon redefining the receiver state as $\ket{B'}=s\ket{B}$, we obtain the following matrix representation of $P\hat{H}P$ in the ordered basis $\{\ket{A},\ket{L},\ket{R},\ket{B'}\}$:
\begin{equation}
    H_{\mathrm{eff}}=
    \begin{pmatrix}
        0&u&0&0\\
        u&0&E&0\\
        0&E&0&u\\
        0&0&u&0
    \end{pmatrix},
    \label{eq:eff_hamiltonian}
\end{equation}
where $E$ and $u$ are given by Eqs.~\eqref{eq:ssh_edge_energy_exact} and \eqref{eq:ssh_boundary_exact}, respectively. The phase transformation leaves all site populations unchanged but must be accounted for when comparing transfer amplitudes in the effective and full descriptions. Figure~\ref{Fig1}(b) depicts the resulting four-state chain in this phase convention.

Equation~\eqref{eq:eff_hamiltonian} is an exact representation of the projected operator, rather than an exact reduction of the full dynamics. In particular, the boundary interaction can couple the external states to the remaining eigenstates of the isolated channel. Because the edge-mode subspace is invariant under $\hat{H}_0$, the discarded coupling $Q\hat{H}P$ arises entirely from $\hat{V}$. Writing $b=u/J_0$ for the magnitude of the edge-mode amplitude at either boundary, we obtain
\begin{equation}
    g_H\equiv\|Q\hat{H}P\|_2
    =J_0\sqrt{1-b^2}=\sqrt{J_0^2-u^2},
    \label{eq:eff_discarded_coupling}
\end{equation}
where $\|\cdot\|_2$ denotes the spectral norm. Indeed, the only nonzero columns of the discarded coupling in the retained basis are proportional to $Q\ket{1}$ and $Q\ket{N}$. These vectors have equal norms $\sqrt{1-b^2}$ and are orthogonal because they belong to opposite sublattices.

The topological character of the isolated SSH channel provides the localized states that mediate the transfer. The resulting four-state dynamics, however, is governed by the competition between the edge-mode hybridization energy $E$ and the effective boundary coupling $u$. Its transfer properties therefore depend on spectral commensurability rather than on topology alone.

The relevance of the discarded coupling also depends on the spectral separation between the retained and excluded sectors. When the spectra of the two diagonal blocks are separated, weak coupling between them suppresses hybridization; nevertheless, small energy shifts may lead to appreciable phase errors over long evolution times. To quantify the dynamical occupation of the excluded sector, we introduce the leakage probability
\begin{equation}
    P_{\mathrm{leak}}(t)=\bra{\psi(t)}Q\ket{\psi(t)},
    \label{eq:eff_leakage}
\end{equation}
where $\ket{\psi(t)}$ is evolved under the full Hamiltonian, starting from $\ket{A}$. This quantity measures the total population of the channel modes omitted by the effective description. A small leakage probability is not sufficient to establish agreement between the full and projected dynamics, since it does not constrain the relative phases of the retained amplitudes.

In the following, we distinguish the fidelity obtained from the full Hamiltonian, denoted by $F_B^{\mathrm{full}}(t)$, from that obtained using Eq.~\eqref{eq:eff_hamiltonian} with the exact finite-size parameters, denoted by $F_B^{\mathrm{eff}}(t)$. We also consider the asymptotic description, $F_B^{\mathrm{as}}(t)$, in which $E$ and $u$ are replaced by $E_{\mathrm{as}}$ and $u_{\mathrm{as}}$ [Eqs.~\eqref{eq:ssh_edge_energy_asymptotic} and \eqref{eq:ssh_boundary_asymptotic}]. The comparison of $F_B^{\mathrm{full}}$ with $F_B^{\mathrm{eff}}$ quantifies the error associated with the truncation of the Hilbert space, whereas the comparison of $F_B^{\mathrm{eff}}$ with $F_B^{\mathrm{as}}$ isolates the effect of the asymptotic approximations within the four-state description.

\subsection{Analytical transfer dynamics}\label{sec:effective_dynamics}

The reflection symmetry of Eq.~\eqref{eq:eff_hamiltonian} permits its decomposition into two independent parity sectors, labeled by $p=\pm1$ (Appendix~\ref{app:effective_propagator}). The characteristic polynomial of $H_{\mathrm{eff}}$ is consequently $z^4-(E^2+2u^2)z^2+u^4$, and its eigenvalues are
\begin{equation}
    \lambda_{p,\nu}=\frac{pE+\nu\kappa}{2},
    \qquad \kappa=\sqrt{E^2+4u^2},
    \label{eq:eff_eigenvalues}
\end{equation}
where $\nu=\pm1$.

With $X=Et/(2\hbar)$ and $Y=\kappa t/(2\hbar)$, the four-state amplitudes follow from the parity-sector propagators, as detailed in Appendix~\ref{app:effective_propagator}. The physical transfer amplitude is $f_{\mathrm{eff}}(t)=s c_{B'}(t)$, with $c_{B'}(t)$ given by Eq.~\eqref{eq:eff_amplitudes}, and the corresponding excitation-transfer fidelity is
\begin{equation}
    F_B^{\mathrm{eff}}(t)=
    \left(\sin X\cos Y-\frac{E}{\kappa}\cos X\sin Y\right)^2.
    \label{eq:eff_fidelity}
\end{equation}
These expressions are exact within the projected model. The amplitude is purely imaginary, consistent with the bipartite structure and real couplings of the original chain.

In terms of the dimensionless variables $q=u/E$ and $x=Et/\hbar$, Eq.~\eqref{eq:eff_fidelity} becomes
\begin{equation}
\begin{aligned}
    F_B^{\mathrm{eff}}(x;q)=\bigg[&\sin\frac{x}{2}
    \cos\frac{x\sqrt{1+4q^2}}{2}\\
    &-\frac{\cos(x/2)}{\sqrt{1+4q^2}}
    \sin\frac{x\sqrt{1+4q^2}}{2}\bigg]^2.
\end{aligned}
    \label{eq:eff_universal_fidelity}
\end{equation}
Thus, apart from the overall time scale set by $E$, the transfer dynamics within the four-state approximation is controlled by a single dimensionless parameter.

In the regime $u\ll E$, the low-frequency contribution dominates, giving
\begin{equation}
    F_B^{\mathrm{eff}}(t)\simeq
    \sin^2\left(\frac{(\kappa-E)t}{2\hbar}\right).
    \label{eq:eff_weak_boundary}
\end{equation}
Since $(\kappa-E)/2\simeq u^2/E$, the characteristic time of the first high-fidelity transfer is $\pi\hbar E/(2u^2)$. In the opposite regime, $E\ll u$, the term proportional to $E/\kappa$ in Eq.~\eqref{eq:eff_fidelity} is small, and the leading contribution is
\begin{equation}
    F_B^{\mathrm{eff}}(t)\simeq
    \sin^2\left(\frac{Et}{2\hbar}\right)
    \cos^2\left(\frac{\kappa t}{2\hbar}\right).
    \label{eq:eff_strong_boundary}
\end{equation}
The first maximum of the slow envelope occurs at $t=\pi\hbar/E$, whereas the rapid oscillations are governed by $\kappa/(2\hbar)\simeq u/\hbar$. Retaining the exact frequency in Eq.~\eqref{eq:eff_strong_boundary} avoids secular phase errors that may arise from replacing $\kappa$ by $2u$ over sufficiently long times. In either limiting regime, the exact fidelity maximum depends on the relative phases of the spectral components. The intermediate regime $u\sim E$ is therefore of particular interest, since it permits the competition between the two energy scales to be exploited through spectral commensurability.

\subsection{Resonant transfer conditions}\label{sec:resonant_transfer}

\begin{figure*}[t]
    \centering
    \includegraphics[width=\textwidth]{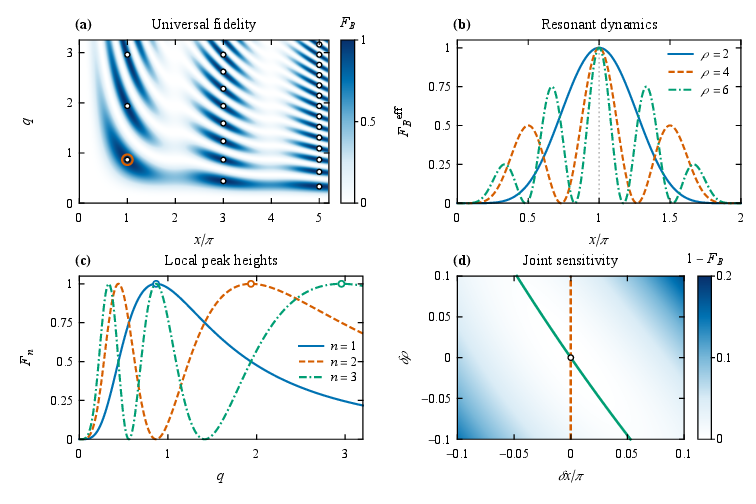}
    \caption{Universal transfer dynamics of the effective four-state Hamiltonian, with $q=u/E$, $x=Et/\hbar$, and $\rho=\sqrt{1+4q^2}$. (a) Receiver population $F_B^{\mathrm{eff}}(x,q)$. Open circles mark exact PST points satisfying $x=(2m+1)\pi$ and $\rho=2n/(2m+1)$; the orange ring highlights the fundamental resonance. Repeated PST events are included. (b) Time evolution for the three $m=0$ resonances with $\rho=2$, $4$, and $6$. At fixed $E$, all three attain unity at $x=\pi$. (c) Heights $F_n=\sin^2(n\pi/\rho)$ of the first three peak branches, with open circles indicating the $m=0$ resonances. The peak times vary with $q$. (d) Exact infidelity $1-F_B^{\mathrm{eff}}$ near the fundamental resonance, where $\delta x=x-\pi$ and $\delta\rho=\rho-2$. The orange dashed line corresponds to retrieval at the nominal dimensionless time $x=\pi$, and the green solid curve follows the first peak, $x=2\pi/\rho$. The open circle marks the unperturbed resonance. All panels refer exclusively to the effective Hamiltonian.}
    \label{Fig3}
\end{figure*}

We now establish the conditions for perfect state transfer (PST) within the four-state description. These conditions are a particular realization of the spectral constraints for PST in nearest-neighbor spin chains \cite{karbach2005spin,vinet2012construct}. Throughout this subsection, $E,u>0$, and we use the dimensionless variables $q=u/E$, $x=Et/\hbar$, and $\rho=\kappa/E=\sqrt{1+4q^2}$. According to Eq.~\eqref{eq:eff_amplitudes}, the total population of the two localized channel states is $(4u^2/\kappa^2)\sin^2 Y$. For unit transfer fidelity this population must vanish, which requires $Y=n\pi$, with $n$ a positive integer. At these instants the population of the sender is $\cos^2 X$; its vanishing requires $X=(2m+1)\pi/2$, with $m$ a nonnegative integer. Conversely, these two conditions imply unit fidelity. Hence, the necessary and sufficient conditions for PST in the effective model are
\begin{equation}
    q_{m,n}=\frac{1}{2}\sqrt{\frac{4n^2}{(2m+1)^2}-1},
    \qquad n\geq m+1,
    \label{eq:res_q}
\end{equation}
with transfer times
\begin{equation}
    t_{m,n}=\frac{(2m+1)\pi\hbar}{E}.
    \label{eq:res_time}
\end{equation}
The integer pairs in Eq.~\eqref{eq:res_q} need not correspond to distinct coupling ratios: pairs related by a common odd integer factor in $2n$ and $2m+1$ yield recurrences at the same ratio. Figure~\ref{Fig3}(a) shows the universal transfer probability and the corresponding PST points within the displayed range of $x$ and $q$.

The temporal extrema can also be characterized analytically. Writing $F_B^{\mathrm{eff}}(x;q)=A^2(x;q)$, where $A$ is the real expression inside the square brackets in Eq.~\eqref{eq:eff_universal_fidelity}, we obtain by differentiation
\begin{equation}
    \frac{\partial A}{\partial x}=-\frac{2q^2}{\rho}
    \sin\frac{x}{2}\sin\frac{\rho x}{2}.
    \label{eq:res_derivative}
\end{equation}
For nonzero fidelity, the stationary points therefore satisfy either $\sin(x/2)=0$ or $\sin(\rho x/2)=0$. At stationary points with nonzero fidelity, the second derivative of the fidelity is positive for the former type and negative for the latter. Zeros of the fidelity cannot be strict local maxima. It follows that all nonzero local maxima are located at
\begin{equation}
    t_n=\frac{2n\pi\hbar}{\kappa},\qquad
    F_n=\sin^2\left(\frac{n\pi}{\rho}\right),
    \label{eq:res_peaks}
\end{equation}
where $n=1,2,\ldots$ and only terms with $F_n>0$ are retained. Equation~\eqref{eq:res_peaks} provides a direct means of identifying the earliest local maximum above a prescribed fidelity threshold, without a temporal grid search. This peak time is distinct from the first time at which the fidelity crosses that threshold. The first three peak branches are shown in Fig.~\ref{Fig3}(c), where unit-height points identify exact resonances and the associated peak times vary with $q$.

The peak sequence also distinguishes three types of transfer behavior, in the spirit of the arithmetic classification of state transfer in spin chains \cite{godsil2012number,vinet2012almost}. If $\rho=p/d$ is rational, with coprime positive integers $p>d$, the set of peak heights is periodic in $n$. When $p$ is even, $d$ is odd and the first unit-fidelity peak occurs at $n=p/2$, or $x=d\pi$. When $p$ is odd, the peak sequence instead has a maximum
\begin{equation}
    F_{\max}^{\mathrm{eff}}=\cos^2\left(\frac{\pi}{2p}\right)<1.
    \label{eq:res_rational_max}
\end{equation}
If $\rho$ is irrational, the fractional parts of $n/\rho$ are dense in the unit interval. Thus, the fidelity approaches unity arbitrarily closely but never reaches it at finite time. The latter case corresponds to pretty good state transfer (PGST) without PST. This classification is mathematical and does not provide a uniform upper bound on the waiting time required to achieve a given fidelity. Practical applications therefore require a finite observation window or a prescribed fidelity threshold.

For fixed $u$, substitution of Eq.~\eqref{eq:res_q} into Eq.~\eqref{eq:res_time} gives
\begin{equation}
    t_{m,n}=\frac{\pi\hbar}{2u}
    \sqrt{4n^2-(2m+1)^2}.
    \label{eq:res_fixed_u_time}
\end{equation}
Since $n\geq m+1$, the radicand is bounded below by $4m+3$. The minimum PST time at fixed $u$ is consequently attained at $(m,n)=(0,1)$, for which
\begin{equation}
    \frac{u}{E}=\frac{\sqrt{3}}{2},\qquad
    t_{0,1}=\frac{\sqrt{3}\pi\hbar}{2u}.
    \label{eq:res_first}
\end{equation}
At the fundamental resonance, the effective couplings $(u,E,u)$ are proportional to $(\sqrt{3},2,\sqrt{3})$, corresponding to the four-site instance of the perfect-state-transfer chains introduced by Christandl et al.~\cite{christandl2004perfect,
christandl2005perfect}. In the present system, however, this coupling pattern emerges in the projected subspace of an extended
dimerized channel rather than being directly engineered throughout the microscopic chain. At this resonance, the effective energy spectrum is equally spaced, and Eq.~\eqref{eq:eff_fidelity} reduces to
\begin{equation}
    F_B^{\mathrm{eff}}(t)=\sin^6\left(\frac{Et}{2\hbar}\right).
    \label{eq:res_sin6}
\end{equation}
The optimality statement in Eq.~\eqref{eq:res_first} is restricted to exact PST in the effective model at fixed $u$. In the microscopic SSH chain, $E$ and $u$ generally change together as the internal couplings are varied. By contrast, at fixed $E$, all resonances with $m=0$ share the same PST time $\pi\hbar/E$. Figure~\ref{Fig3}(b) illustrates this common transfer time for $\rho=2,4,6$, with the fundamental resonance displaying the broadest peak at fixed $E$.

To characterize sensitivity to timing errors, we define the local temporal curvature $\mathcal C_n=-\partial_t^2 F_B^{\mathrm{eff}}(t_n)$. Direct differentiation of Eq.~\eqref{eq:res_derivative} yields
\begin{equation}
    \mathcal C_n=\frac{2u^2}{\hbar^2}F_n.
    \label{eq:res_curvature}
\end{equation}
In particular, all exact PST peaks have the same quadratic temporal curvature at fixed $u$. Higher-order terms, finite-width intervals, and the dependence of $u$ on the microscopic parameters may nevertheless distinguish different resonances. Near a PST peak the infidelity due to a small timing error $\delta t$ is $1-F_B^{\mathrm{eff}}=u^2(\delta t)^2/\hbar^2+O((\delta t)^4)$, the absence of odd terms following from the local reflection symmetry of the fidelity about a PST time.

Finally, let $x_0=(2m+1)\pi$ and $\rho_0=2n/(2m+1)$ denote a resonant pair. For small deviations $\delta x$ and $\delta\rho$, define $\delta X=\delta x/2$ and $\delta Y=(\rho_0\delta x+x_0\delta\rho)/2$ to linear order. The leading infidelity is
\begin{equation}
    1-F_B^{\mathrm{eff}}=\delta X^2+\delta Y^2
    -\frac{2}{\rho_0}\delta X\delta Y+O(\delta^3),
    \label{eq:res_joint_loss}
\end{equation}
where $\delta$ denotes the common small-deviation scale. At fixed $x=x_0$, this gives an infidelity $x_0^2(\delta\rho)^2/4$ to quadratic order. If the retrieval time is adjusted to follow the $n$th peak, $x_n=2n\pi/\rho$, the infidelity is instead $x_0^2(\delta\rho)^2/(4\rho_0^2)$ to the same order. These results distinguish the effect of spectral detuning at a prescribed dimensionless retrieval time from that remaining after retiming. At fixed $E$, this comparison is equivalent to one at a prescribed physical time. When $E$ also varies, however, its contribution to $\delta x$ must be taken into account. Figure~\ref{Fig3}(d) illustrates this distinction using the exact effective infidelity near the fundamental resonance: following the first peak reduces the leading loss from spectral detuning by a factor of four compared with nominal-time retrieval. In the full SSH system, additional spectral shifts and population leakage can limit the attainable fidelity even when the projected resonance condition is satisfied; these effects must be quantified using the full Hamiltonian.

\subsection{Transfer optimization and numerical validation}\label{sec:transfer_optimization}

The resonant conditions derived in Sec.~\ref{sec:resonant_transfer} provide a starting point for optimizing the microscopic couplings. In the full system, however, perfect synchronization of the projected spectrum does not imply perfect synchronization of all eigenmodes. We therefore distinguish two optimization objectives: maximizing the receiver population and minimizing the time required to attain a prescribed receiver population. We use $J_0$ as the reference energy scale and introduce the dimensionless variables $w=J_w/J_0$, $v=J_v/J_0$, and $\tau=J_0t/\hbar$. The optimization objectives in a prescribed compact domain $\mathcal D$ are
\begin{equation}
 F_{\max}(\mathcal D)=\max_{(w,\tau)\in\mathcal D}F_B^{\mathrm{full}}(w,\tau)
 \label{eq:opt_max_fidelity}
\end{equation}
and
\begin{equation}
 \tau_{\min}(F_*)=\min\{\tau:(w,\tau)\in\mathcal D,\ F_B^{\mathrm{full}}(w,\tau)\geq F_*\},
 \label{eq:opt_min_time}
\end{equation}
provided that the feasible set is nonempty. The first threshold crossing generally precedes the corresponding local fidelity maximum. To avoid subtractive cancellation close to unit fidelity, we evaluate the infidelity directly from the normalized full-system state,
\begin{equation}
 \mathcal I(w,\tau)=\sum_{j\ne B}|\langle j|\psi(\tau)\rangle|^2=1-F_B^{\mathrm{full}}(w,\tau).
 \label{eq:opt_stable_loss}
\end{equation}

\begin{figure*}[t]
    \centering
    \includegraphics[width=\textwidth]{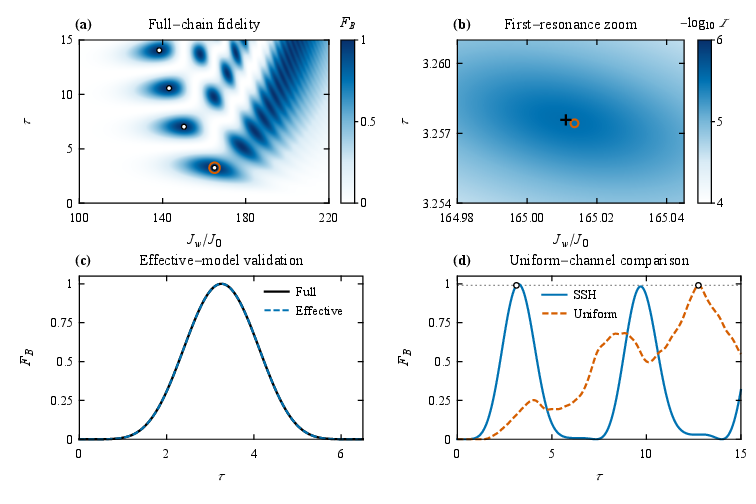}
    \caption{Resonance-guided transfer optimization for $N=18$, with energies in units of $J_0$ and dimensionless time $\tau=J_0t/\hbar$. (a) Full-chain receiver population $F_B^{\mathrm{full}}$ as a function of $J_w/J_0$ and $\tau$ for $J_v/J_0=300$. Open circles indicate the first four $m=0$ resonances predicted by the effective Hamiltonian; the orange ring highlights the fundamental resonance. (b) Magnification of the fundamental-resonance region, showing $-\log_{10}\mathcal I$, where $\mathcal I=1-F_B^{\mathrm{full}}$ is computed from the nonreceiver populations. The orange ring and black cross indicate the projected resonance and the locally optimized full-chain candidate, respectively. (c) Full and effective dynamics at the same optimized coupling $J_w/J_0\simeq165.011085$, with the effective parameters evaluated for that coupling. (d) Full-chain dynamics for the SSH channel ($J_v/J_0=300$, $J_w/J_0\simeq165.726216689$) and uniform channel ($J_c/J_0\simeq7.206315374$), at the couplings associated with the earliest numerically found crossings of the common threshold $F_B=0.99$ (horizontal dotted line). Open circles mark those crossings, at $\tau\simeq3.124845$ and $12.753463$, respectively. The comparison uses a common ceiling on individual internal couplings and a common time horizon, not an equal total coupling budget. The optimized points and threshold crossings are finite-search candidates, not certified global optima.}
    \label{Fig4}
\end{figure*}

As a representative example, we fix $N=18$ and $J_v=300J_0$, and consider $100\leq w\leq220$ and $0\leq\tau\leq15$. We first evaluate the transfer dynamics by spectral decomposition of the full Hamiltonian on a rectangular grid with spacings $\Delta w=0.25$ and $\Delta\tau=0.002$. To resolve the narrow high-fidelity regions that may be missed by this grid, we supplement it with resonance-guided local optimization. The effective parameters are computed from the smallest singular value of the off-diagonal block of the isolated SSH channel and the boundary weight of its corresponding singular vector. In particular, $u\leq J_0$ implies the lower bound
\begin{equation}
 \tau_{m,n}\geq\frac{\pi}{2}\sqrt{4n^2-(2m+1)^2},
 \label{eq:opt_enum_bound}
\end{equation}
which restricts the enumeration of candidate resonances within the prescribed time interval. We retain primitive pairs satisfying $\gcd(2n,2m+1)=1$, and include their odd repetitions whenever these lie inside the time window. The resulting 18 primitive candidates and one repeated event are used as initial conditions for multistart optimization within $|w-w_{m,n}|\leq1$ and $|\tau-\tau_{m,n}|\leq0.15$, intersected with $\mathcal D$. Figure~\ref{Fig4}(a) illustrates the full-chain transfer landscape and marks the projected locations of the first four $m=0$ resonances.

Table~\ref{tab:opt_resonances} compares the first four primitive $m=0$ resonances before and after local optimization. The fundamental resonance yields the highest fidelity and shortest transfer time among these candidates. Its small displacement from the projected prediction [Fig.~\ref{Fig4}(b)] illustrates the accuracy of the effective model as a guide to local optimization, without establishing a global optimum.

\begin{table}[t]
 \caption{Resonance-guided local optimization of the first four $m=0$ resonances for $N=18$ and $J_v/J_0=300$. The infidelities are expressed in units of $10^{-6}$. Subscripts $0$ and $\mathrm{opt}$ denote the projected resonance and the locally optimized full-system result, respectively.}
 \label{tab:opt_resonances}
 \begin{ruledtabular}
 \begin{tabular}{ccccc}
 $n$ & $w_{\mathrm{opt}}$ & $\tau_{\mathrm{opt}}$ & $10^6\mathcal I_0$ & $10^6\mathcal I_{\mathrm{opt}}$ \\
 \hline
 1 & 165.011085 & 3.257572 & 2.97755 & 2.94803 \\
 2 & 150.301014 & 7.030077 & 6.04756 & 5.66880 \\
 3 & 143.147013 & 10.574048 & 11.06926 & 11.02362 \\
 4 & 138.400955 & 14.052662 & 3.97029 & 3.93092
 \end{tabular}
 \end{ruledtabular}
\end{table}

For the optimized first resonance, the full-chain infidelity is approximately $2.94803\times10^{-6}$. Its decomposition into population outside the retained subspace and residual population in the retained states other than Bob gives $P_{\mathrm{leak}}\simeq2.94798\times10^{-6}$ and $P_{\mathrm{res}}\simeq4.79\times10^{-11}$. Thus, at this particular retrieval time, leakage accounts for almost all of the remaining infidelity, even though its absolute magnitude is very small. Figure~\ref{Fig4}(c) further illustrates the agreement between the full and effective time evolutions when both are evaluated at the same optimized microscopic coupling.

For a prescribed threshold $F_*$, we refine the earliest sampled crossing at each coupling and locally optimize the coupling and time, also using resonance-guided initial candidates. Table~\ref{tab:opt_thresholds} reports the earliest crossing candidates within numerical tolerance. More demanding thresholds require later retrieval, and no candidate reaches $F_*=0.999999$ in the specified domain. These finite-search results neither establish unattainability of this threshold nor constitute certified global minima or a complete Pareto frontier.

\begin{table}[t]
 \caption{Earliest threshold-crossing candidates identified within numerical tolerance for the same physical parameters as in Table~\ref{tab:opt_resonances} and the search domain $100\leq w\leq220$ and $0\leq\tau\leq15$. A dash indicates that no qualifying point was found by the finite search.}
 \label{tab:opt_thresholds}
 \begin{ruledtabular}
 \begin{tabular}{ccc}
 $F_*$ & $w$ & $\tau$ \\
 \hline
 0.99 & 165.72622 & 3.124845 \\
 0.999 & 165.22917 & 3.216032 \\
 0.9999 & 165.07381 & 3.245400 \\
 0.99999 & 165.02690 & 3.254510 \\
 0.999999 & -- & --
 \end{tabular}
 \end{ruledtabular}
\end{table}

Motivated by earlier comparisons of transfer in uniform and dimerized chains \cite{serra2025perfect} and by studies of boundary-controlled spin chains \cite{zwick2012spin}, we compare the resonantly tuned SSH channel with a uniform internal channel, $J_w=J_v=J_c$, keeping the same channel length, external coupling, upper bound on the internal couplings, and time horizon. In the strong-coupling interval $100\leq J_c/J_0\leq300$, sampled with spacing $0.5$, the largest sampled receiver population is approximately $0.02223$, whereas at $J_c=300J_0$ it is approximately $0.002488$. To avoid restricting the comparison to a regime that is unfavorable to the uniform channel, we extend the search to $0\leq J_c/J_0\leq100$, with coupling spacing $0.1$ and time spacing $0.002$, followed by local refinement. The decoupled internal channel at $J_c=0$ does not mediate transfer. The best uniform-channel candidate found has $J_c/J_0\simeq7.075351$, $\tau\simeq12.981518$, and $F_B^{\mathrm{full}}\simeq0.992359879$. For a common threshold of $F_*=0.99$, the earliest crossing candidates occur at $\tau\simeq12.753463$ for the uniform channel and $\tau\simeq3.124845$ for the dimerized channel, corresponding to a speedup of approximately $4.08$ for the latter. Figure~\ref{Fig4}(d) shows the two transfer curves at the couplings associated with these threshold-crossing candidates. Thus, within the parameter ranges and time horizon investigated, the dimerized channel provides both faster high-fidelity transfer and a smaller best-found infidelity. These comparisons are based on finite searches and local refinement rather than certified global optima. Moreover, the two protocols share a common upper bound on individual internal couplings, but not an equal sum of internal coupling strengths; the results should not be interpreted as an advantage under an equal total coupling budget or at arbitrary evolution times.

\subsection{Scalability and temporal sensitivity}\label{sec:scalability}

The high transfer fidelities found in the previous subsection raise the question of how the required coupling hierarchy depends on the length of the channel. We restrict this analysis to the fundamental effective resonance, Eq.~\eqref{eq:res_first}, and keep $J_0$ fixed. With $M=N/2$, $r=J_w/J_v$, and $b=u/J_0$, the exact hyperbolic parametrization of Sec.~\ref{sec:ssh_edge_modes} gives
\begin{equation}
 r(\eta)=\frac{\sinh(M\eta)}{\sinh[(M+1)\eta]},\quad
 b(\eta)=\frac{\sinh(M\eta)}{\sqrt{\sum_{j=1}^M\sinh^2(j\eta)}}.
 \label{eq:scale_param}
\end{equation}
As $E/J_v=\sinh\eta/\sinh[(M+1)\eta]$, the exact projected resonance condition can be expressed as
\begin{equation}
 v=\frac{2b(\eta)}{\sqrt{3}}
 \frac{\sinh[(M+1)\eta]}{\sinh\eta},\qquad
 \tau_{\rm res}=\frac{\sqrt{3}\pi}{2b(\eta)}.
 \label{eq:scale_exact}
\end{equation}
The ratio $\sinh[(M+1)\eta]/\sinh\eta$ is strictly increasing for $\eta>0$. Moreover, $b(\eta)$ increases because each ratio $\sinh(j\eta)/\sinh(M\eta)$ with $j<M$ decreases with $\eta$. Thus, for a given $M$, the first hyperbolic resonance is unique whenever
\begin{equation}
 v>v_{\rm c}(M)=\sqrt{\frac{8M(M+1)}{2M+1}},
 \label{eq:scale_threshold}
\end{equation}
where the threshold follows from the limit $\eta\to0^+$. This is a condition for the projected hyperbolic resonance, not a guarantee of high fidelity in the full chain. In particular, near this threshold the separation from the remaining channel modes need not be large.

\begin{figure*}[t]
\centering
\includegraphics[width=\textwidth]{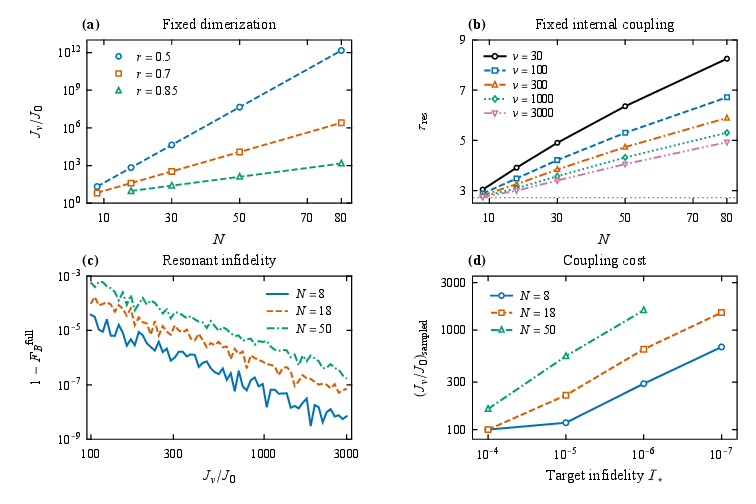}
\caption{Scalability along the fundamental effective resonance, with $r=J_w/J_v$, $v=J_v/J_0$, and $\tau=J_0t/\hbar$. (a) Required internal coupling $v$ as a function of the even channel length $N$ for fixed $r=0.5$, $0.7$, and $0.85$. Open symbols denote the exact finite-size projected resonance; dashed curves show the large-$N$ approximation in Eq.~\eqref{eq:scale_fixed_r}. Only configurations admitting a hyperbolic edge-mode solution are included. (b) Projected resonance time $\tau_{\rm res}$ versus $N$ for fixed $v=30$, $100$, $300$, $1000$, and $3000$, with $r$ adjusted to maintain the resonance. The horizontal dotted line marks the fixed-$N$, large-$v$ limit $\sqrt{3}\pi/2$. (c) Full-chain infidelity evaluated at the projected resonance time for $N=8$, $18$, and $50$, with 65 logarithmically spaced values of $v$ between $100$ and $3000$ for each length. (d) Smallest sampled value of $v$ attaining the prescribed infidelity $\mathcal I_*$ in the same scan. The missing point for $N=50$ at $\mathcal I_*=10^{-7}$ indicates that no sampled coupling attained that threshold. Values at $v=100$ coincide with the lower scan boundary. The sampled minima are neither certified global minima nor guarantees of attaining the threshold for all larger couplings. Lines connecting sampled points in (b)--(d) are guides to the eye.}
\label{Fig5}
\end{figure*}

At fixed $r<1$ and large $M$, Eqs.~\eqref{eq:ssh_edge_energy_asymptotic} and \eqref{eq:ssh_boundary_asymptotic} yield
\begin{equation}
 v\simeq\frac{2r^{-M}}{\sqrt{3(1-r^2)}},\qquad
 \tau_{\rm res}\simeq\frac{\sqrt{3}\pi}{2\sqrt{1-r^2}}.
 \label{eq:scale_fixed_r}
\end{equation}
Figure~\ref{Fig5}(a) compares the exact finite-size resonance with the asymptotic coupling requirement for three fixed values of $r$. At $r=0.7$, for example, the exact required $v$ increases from approximately $40.0$ at $N=18$ to $2.54\times10^6$ at $N=80$, while the predicted time approaches $3.81\hbar/J_0$. These extreme values follow from the projected resonance formula; we do not infer full-chain fidelities from machine-precision propagation at such scales. The asymptotically length-independent time requires exponentially increasing internal couplings and therefore does not circumvent local propagation constraints at bounded coupling strengths. This result should be distinguished from the length-independent scattering group delay reported for open SSH networks \cite{chang2026short}, which does not necessarily imply high transmission efficiency or length-independent coherent state transfer between external qubits.

Conversely, at fixed $M$ and increasing $v$, the resonance is maintained by reducing $r$. In the large-$v$ limit, $r\sim[2/(\sqrt{3}v)]^{1/M}$, $b\to1$, and $\tau_{\rm res}\to\sqrt{3}\pi/2$. At fixed $v$ and increasing $M$, the resonance instead requires a weaker relative dimerization, until the condition in Eq.~\eqref{eq:scale_threshold} fails. The resulting increase in projected transfer time with channel length for the sampled fixed values of $v$ is shown in Fig.~\ref{Fig5}(b). These distinct limits should not be conflated.

A bound on the projection error can be obtained without assuming a smooth power law for the microscopic infidelity. In Appendix~\ref{app:projection_bound}, we derive a bound $L(\tau)=g[2+\tau(a_0+g)]/\Delta$ on the norm of the excluded component using Duhamel's formula, with $g=g_H/J_0=\sqrt{1-b^2}$,
$\Delta=v(1-r)$, and $a_0=\|PhP\|_2$ for $h=H/J_0$. At the exact effective PST time the projected evolution has support only at Bob, so that
\begin{equation}
 1-F_B^{\rm full}(\tau_{\rm res})\leq
 L(\tau_{\rm res})^2[1+g^2\tau_{\rm res}^2].
 \label{eq:scale_loss_bound}
\end{equation}
This conservative bound establishes an $O(v^{-2})$ upper envelope at fixed $M$ as $v\to\infty$ along the fundamental resonance. In fact, for fixed $M\geq2$ and $\eta\to\infty$, Eq.~\eqref{eq:scale_param} gives $1-b^2=O(e^{-2\eta})=O(r^2)$. Consequently, $g=O(r)$ and $L(\tau_{\rm res})=O(v^{-1-1/M})$, yielding the stronger upper bound $O(v^{-2-2/M})=O(v^{-2-4/N})$. Neither statement implies a matching lower bound or a universal fitted exponent for the actual infidelity. Oscillations due to the phases of the excluded modes remain possible.

We tested the resonance using the full Hamiltonian for $N=8,18,30,50,80$ and $v=30,100,300,1000,3000$. For example, at $N=18$, increasing $v$ from $300$ to $1000$ reduces the full-chain infidelity at the predicted resonance from $2.98\times10^{-6}$ to $2.43\times10^{-7}$, with the dimensionless time decreasing from $3.2574$ to $3.0984$. At $v=3000$, all five sampled lengths attain infidelities below $10^{-6}$ at the projected resonance. Local numerical refinements yield slightly lower infidelities but are not required to reach this threshold in these examples. A logarithmic scan of $65$ values of $v$ between $100$ and $3000$ for each of $N=8,18,50$ reveals oscillations about the decreasing trend [Fig.~\ref{Fig5}(c)]. Least-squares fits of $\ln(1-F_B^{\rm full})$ against $\ln v$ yield effective decay exponents of approximately $2.51$, $2.30$, and $2.24$, respectively. These exponents characterize the decay over the sampled intervals and should not be interpreted as asymptotic scaling exponents. Figure~\ref{Fig5}(d) translates the same scan into a coupling requirement for prescribed infidelity thresholds. The absence of a point for $N=50$ at $\mathcal I_*=10^{-7}$ indicates that no sampled coupling meets that threshold. In particular, the minimum sampled coupling attaining a prescribed fidelity need not be a globally minimal coupling or a guarantee of that fidelity at every larger coupling.

For the fundamental effective resonance, Eq.~\eqref{eq:res_sin6} also permits an exact characterization of temporal sensitivity. The width of the connected interval surrounding the PST time in which $F_B^{\rm eff}\geq F_*$ is
\begin{equation}
 \Delta\tau(F_*)=\frac{4J_0}{E}\arccos(F_*^{1/6}),\quad 0<F_*<1.
 \label{eq:scale_width}
\end{equation}
This width decreases as $b$ increases along the resonance, even though the transfer becomes faster. For small $1-F_*$, it reduces to $2\sqrt{1-F_*}/b$. The expression concerns the effective model; finite peak height and rapid oscillations can change the corresponding full-chain retrieval interval. Thus, the coupling cost, retrieval time, and timing tolerance must all be distinguished when assessing scalability.

\section{Robustness against disorder}\label{sec:disorder}

We investigate the robustness of resonant quantum state transfer against static disorder, distinguishing the roles of chiral symmetry, reflection symmetry, and spatial correlations. Diagonal and off-diagonal perturbations affect spin-chain transfer protocols differently \cite{petrosyan2010state,bruderer2012exploiting,zwick2012spin}, while spatial correlations can influence robustness in driven SSH protocols \cite{dangelis2020fast}. Here, we consider autonomous dynamics with clean parameters chosen from Eq.~\eqref{eq:scale_exact} and investigate whether disorder-induced resonance detuning can be compensated through static boundary calibration.

\subsection{Disorder model and retrieval strategies}
\label{sec:disorder_model}
For the disorder analysis, we introduce the site labels $\ell_0=A$, $\ell_{N+1}=B$, and $\ell_j=j$ for $1\leq j\leq N$. The Hamiltonian in the single-excitation sector is then
\begin{equation}
\begin{split}
H_{\mathrm{dis}}={}&\sum_{j=0}^{N}J'_j
(\ket{\ell_j}\bra{\ell_{j+1}}
+\ket{\ell_{j+1}}\bra{\ell_j})\\
&+\sum_{j=0}^{N+1}\epsilon_j
\ket{\ell_j}\bra{\ell_j}.
\end{split}
\label{eq:dis_hamiltonian}
\end{equation}
Here, $J_j$ denotes the nominal coupling between sites $\ell_j$ and $\ell_{j+1}$. Both external bonds have nominal strength $J_0$, so that $J_N=J_0$, while $J_j=J_{j,j+1}$ for $1\leq j<N$. The diagonal energies are measured relative to the vacuum energy. For the selected bonds we take $J'_j=J_j(1+W\xi_j)$, where $\xi_j$ is uniformly distributed in $[-1,1]$ and $W$ is the maximum relative deviation. For diagonal disorder, instead, $\epsilon_j=WJ_0\xi_j$ on all sites, including the external qubits. Unperturbed bonds and site energies retain their nominal values. In each realization the perturbations are time independent. The five disorder classes considered are weak bonds, strong bonds, all internal bonds, external bonds, and diagonal energies. We use independent variables or impose reflection correlations, $\xi_j=\xi_{N-j}$ for bonds and $\xi_j=\xi_{N+1-j}$ for sites, with independent variables for distinct reflection orbits. The marginal distributions are identical for the independent and reflection-correlated ensembles. Bond disorder preserves chiral symmetry, while diagonal disorder generally breaks it. Reflection-correlated perturbations preserve reflection symmetry irrespective of the disorder class.

Let $t_0=\pi\hbar/E$ be the nominal resonant time of the clean channel, with corresponding dimensionless time $\tau_0=J_0t_0/\hbar=\pi J_0/E$. For the disordered system, the transfer amplitude is $f(\tau)=\bra{B}\exp(-iH_{\mathrm{dis}}\tau/J_0)\ket{A}$. We compare fixed-time retrieval, $F_0=|f(\tau_0)|^2$, with retimed retrieval, for which we numerically maximize $|f(\tau)|^2$ over $[0.75\tau_0,1.25\tau_0]$. The numerical estimate is denoted $F_1$; the nominal time and both endpoints are always included. Retiming presupposes knowledge of the realization and does not entail time-dependent coupling control. The search uses 801 evenly spaced time points and local refinement of the three highest sampled interior maxima. Refinement to 3201 points on 160 matched realizations at $N=18$, $J_v/J_0=300$, and $W=0.1$ changes the estimated maximum by less than $2\times10^{-15}$ in the Python implementation. This finite test is not a certification of a global maximum for every realization.

The excitation-transfer fidelity $F_B=|f|^2$ does not in general determine the fidelity of an arbitrary input qubit. Following Eq.~\eqref{eq:qst_average_fixed}, the Bloch-sphere-averaged fidelity for a prescribed receiver-side phase correction $\phi_0$ is
\begin{equation}
 \overline{\mathcal{F}}_{\phi_0}(\tau)
 =\frac{1}{2}+\frac{|f(\tau)|^2}{6}
 +\frac{\mathrm{Re}[e^{-i\phi_0}f(\tau)]}{3},
 \label{eq:dis_qubit_fidelity}
\end{equation}
where $\phi_0=\arg f_{\mathrm{clean}}(\tau_0)$ is the phase correction fixed by the clean protocol. A realization-dependent phase calibration replaces $\mathrm{Re}(f e^{-i\phi_0})$ by $|f|$. We evaluate both fidelities at the same population-optimized time rather than optimizing them independently over time. For real bond couplings, chiral symmetry implies that $f$ is purely imaginary because sites $A$ and $B$ belong to opposite sublattices. Thus, whenever $f\ne0$, its phase is fixed up to a sign, although its magnitude remains unconstrained by this symmetry. Diagonal disorder generally removes this constraint.

\subsection{Spectral diagnostics and sensitivity of edge hybridization}\label{sec:dis_spectrum}

For each realization we diagonalize the isolated perturbed channel and define $P_e$ as the projector onto its two eigenstates of smallest absolute energy. We quantify their spectral separation from the remaining channel eigenstates and the overlap between the perturbed and clean edge subspaces using
\begin{equation}
 \chi_{\rm sp}=\frac{\max_{\alpha\in e}|\varepsilon_\alpha|}{\min_{\beta\notin e}|\varepsilon_\beta|},\qquad
 \mathcal O_e=\frac{1}{2}\mathrm{Tr}(P_e P_e^{(0)}),
 \label{eq:dis_edge_diagnostics}
\end{equation}
where $P_e^{(0)}$ is the clean-channel projector. We also monitor the minimum of the two endpoint weights $\bra{1}P_e\ket{1}$ and $\bra{N}P_e\ket{N}$. These are finite-system spectral and localization diagnostics, not measurements of a disordered bulk topological invariant. The realization-dependent leakage is $P_{\rm leak}=\|(I-P_e)\ket{\psi_{\rm ch}(\tau)}\|^2$, with $\ket{\psi_{\rm ch}}$ the component of the full state on the internal channel. For comparison we also calculate the leakage relative to $P_e^{(0)}$.

An additional diagnostic follows from the full real symmetric Hamiltonian. With normalized eigenvectors $\ket{\varphi_k}$ and eigenvalues $\lambda_k$, the triangle inequality gives the time-independent upper bound
\begin{equation}
 F_B(\tau)\leq \mathcal B=\left(\sum_k |\braket{B|\varphi_k}\braket{\varphi_k|A}|\right)^2\leq1.
 \label{eq:dis_ceiling}
\end{equation}
The second inequality follows from the Cauchy--Schwarz inequality. For a reflection-symmetric chain with nonzero nearest-neighbor couplings, the Jacobi matrix has a simple spectrum, and each eigenstate has definite reflection parity. Consequently $\mathcal B=1$; this is a necessary amplitude-weight condition, not a guarantee of phase synchronization or PST.

To understand the effect of correlated internal disorder, let $E>0$ be the clean edge-mode energy and $\ket{\psi_+}$ its normalized eigenstate. For $1\leq j\leq N-1$, define the dimensionless logarithmic sensitivity
\begin{equation}
 S_j\equiv\frac{\partial\ln E}{\partial\ln J_j}
 =\frac{2J_j}{E}\mathrm{Re}
 [\braket{\psi_+|j}\braket{j+1|\psi_+}].
 \label{eq:dis_gradient}
\end{equation}
The Hellmann--Feynman theorem implies $\delta\ln E=W\sum_j S_j\xi_j+O(W^2)$. Since the clean channel is reflection symmetric, $S_j=S_{N-j}$. For independent internal-bond disorder the leading variance is $W^2\sum_j S_j^2/3$. For reflection-correlated disorder it is $W^2[2\sum_j S_j^2-S_{N/2}^2]/3$. Thus correlation increases the leading variance of the splitting whenever a noncentral sensitivity is nonzero, although it preserves the endpoint spectral-weight condition. This does not by itself determine the fidelity, since the effective boundary couplings can also vary under internal-bond disorder.

The origin of this sensitivity can be further understood in the strongly dimerized limit, where the edge-mode energy is approximately proportional to the product of the weak bonds divided by the product of the strong bonds. Consequently, fluctuations throughout the channel contribute to the logarithm of the edge-mode splitting, even when the spatial profiles of the localized states remain largely unchanged.

\subsection{Numerical results}\label{sec:dis_results}

\begin{figure*}[t]
\centering
\includegraphics[width=\textwidth]{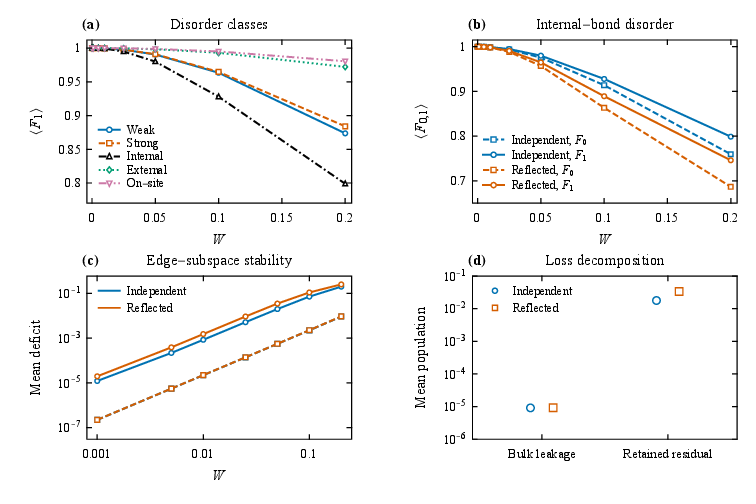}
\caption{Disorder-induced degradation of resonant population transfer for $N=18$ and $J_v/J_0=300$, with the clean channel tuned to the fundamental effective resonance. (a) Mean retimed transfer probability $\langle F_1\rangle$ for the five classes of independent static disorder. Bond perturbations have relative amplitude $W$, whereas the on-site perturbations have absolute amplitude $WJ_0$. (b) Mean fixed-time ($F_0$, dashed curves) and retimed ($F_1$, solid curves) transfer probabilities under independent (blue) and reflection-correlated (orange) internal-bond disorder. (c) Mean retimed infidelity $\langle 1-F_1\rangle$ (solid curves, circles) and mean edge-subspace deficit $1-\langle\mathcal O_e\rangle$ (dashed curves, squares) for the same two ensembles. Only nonzero disorder strengths are shown on the logarithmic axes. (d) Decomposition of the mean retimed infidelity into the realization-dependent bulk leakage $\langle P_{\rm leak}\rangle$ and the retained-subspace residual $\langle 1-F_1-P_{\rm leak}\rangle$, at $W=0.05$. Panels (a)--(c) use 256 realizations per sampled nonzero disorder strength; panel (d) uses 1024 realizations per ensemble. Retiming is restricted to $[0.75\tau_0,1.25\tau_0]$. Lines connecting sampled disorder strengths are guides to the eye.}
\label{Fig6}
\end{figure*}

We first consider $N=18$ and $J_v/J_0=300$, with $J_w/J_0\simeq165.013563$ and $\tau_0\simeq3.257427$. The clean nominal population-transfer probability is approximately $0.9999970225$. We sample $W=0,0.001,0.005,0.01,0.025,0.05,0.1,0.2$, using $256$ independent realizations per nonzero-disorder case for the scans in Figs.~\ref{Fig6}(a)--\ref{Fig6}(c). At $W=0.05$ we additionally use 1024 realizations for internal, external, and diagonal disorder in both correlation classes, including the results in Table~\ref{tab:dis_results} and Fig.~\ref{Fig6}(d). Common random numbers are used for matched comparisons, and each realization is diagonalized independently. Throughout the disorder analysis, angular brackets $\langle\cdot\rangle$ denote averages over disorder realizations, whereas the overbar in $\overline{\mathcal{F}}$ denotes the average over pure input qubit states. Figure~\ref{Fig6} summarizes the effects of static disorder on the transfer probability, the stability of the edge subspace, and the contributions to the transfer infidelity. As shown in Fig.~\ref{Fig6}(a), internal-bond disorder produces the strongest degradation of the transfer probability among the disorder classes investigated, considering the perturbation scales adopted here. Table~\ref{tab:dis_results} presents the ensemble means and standard errors of the retimed probabilities for the larger ensembles. The main numerical results were cross-checked using independent implementations in Wolfram Mathematica and Python, with AI-assisted development of numerical validation routines as described in the AI Use Disclosure.
\begin{table*}[!t]
\caption{Population transfer under static disorder at $N=18$, $J_v/J_0=300$, and $W=0.05$ (1024 realizations per row). The last column gives the empirical fraction of realizations with $F_1\geq0.99$. SE denotes the statistical standard error of the ensemble mean. The diagonal-disorder scale is $WJ_0$, rather than $WJ_v$.}
\label{tab:dis_results}
\begin{ruledtabular}
\begin{tabular}{llcccc}
Disorder & Correlation & $\langle F_0\rangle$ & $\langle F_1\rangle$ & SE$(F_1)$ & $\Pr(F_1\geq0.99)$\\
\hline
Internal & Independent & 0.978141 & 0.982183 & 0.000762 & 0.5547\\
Internal & Reflection & 0.958742 & 0.966313 & 0.001427 & 0.4072\\
External & Independent & 0.996480 & 0.998214 & 0.000040 & 1.0000\\
External & Reflection & 0.995392 & 0.998831 & 0.000033 & 1.0000\\
Diagonal & Independent & 0.998783 & 0.998783 & 0.000026 & 1.0000\\
Diagonal & Reflection & 0.999346 & 0.999346 & 0.000023 & 1.0000\\
\end{tabular}
\end{ruledtabular}
\end{table*}

In the investigated parameter range, reflection-correlated internal-bond disorder degrades transfer more strongly than independent disorder, and retiming alone does not restore near-perfect transfer [Fig.~\ref{Fig6}(b)]. For the larger ensembles at $W=0.05$, the mean edge-subspace overlaps exceed $0.9994$, the mean spectral ratios $\chi_{\rm sp}$ are approximately $0.006$, and the mean realization-dependent leakage at retimed retrieval is of order $10^{-5}$, yet the mean retimed transfer probabilities are only $0.98218$ and $0.96631$ for independent and reflection-correlated disorder, respectively. Figures~\ref{Fig6}(c) and \ref{Fig6}(d) show that the loss predominantly resides in the retained subspace. At the clean configuration, the ratio of the leading-order variance of $\ln E$ under reflection-correlated disorder to that under independent disorder is approximately $1.929$ [Eq.~\eqref{eq:dis_gradient}], consistent with the loss of spectral synchronization despite $\mathcal B=1$ for the reflection-correlated realizations.

The dependence on channel length is investigated with matched ensembles of 256 realizations at $N=8,18,50$ and $J_v/J_0=300$. For independent internal disorder at $W=0.05$, the mean retimed probabilities are $0.99231$, $0.97999$, and $0.94927$, respectively. For reflection-correlated internal disorder they are $0.98663$, $0.96489$, and $0.91446$. Raising $J_v/J_0$ to 1000 for $N=18$ reduces leakage but does not substantially improve the mean transfer probability at fixed relative disorder strength: it is $0.97950$ (independent) or $0.96387$ (reflection-correlated). Thus the clean-system improvement with increasing coupling hierarchy does not automatically carry over to relative coupling disorder.

The ensembles with diagonal disorder illustrate the distinction between excitation-transfer fidelity and average qubit fidelity. At $W=0.2$, the reflection-correlated diagonal ensemble (256 realizations) gives $\langle F_1\rangle\simeq0.98985$, compared with a nominal-phase mean qubit fidelity of $0.98658$ and a realization-dependent phase-corrected value of $0.99661$. Equal values of $W$ do not imply equal absolute perturbation energies for diagonal and internal-bond disorder. These results concern static disorder and bounded retiming, not time-dependent noise or decoherence. 

\subsection{Static restoration of the effective resonance}\label{sec:static_restoration}

To compensate for resonance detuning, we introduce a realization-dependent static calibration of the external couplings $J_A$ and $J_B$, leaving all internal bonds unchanged. Related transfer strategies include static boundary-coupling engineering \cite{wojcik2005unmodulated,banchi2010optimal,zwick2012spin}, Hamiltonian optimization combined with boundary encoding and decoding \cite{keele2022combating}, and periodic boundary modulation \cite{vieira2026parrondo}. Rather than optimizing the microscopic coupling distribution, we use the spectral properties of the realized channel to restore both the equality of the effective boundary couplings and their commensurability with the edge-mode splitting. This provides an analytical compensation strategy whose accuracy and limitations can be assessed through the full-chain dynamics. We restrict it to positive-bond off-diagonal disorder without on-site terms.

\paragraph{Static boundary calibration.} For each realization, the isolated channel has the chiral block form of Eq.~\eqref{eq:ssh_block}, with the perturbed hopping matrix $T_d$. Let $E_d>0$ be its smallest singular value and let $\ket{L_d}$ and $\ket{R_d}$ be the corresponding normalized left and right singular vectors embedded in the odd and even sublattices, respectively. They obey $H_{\rm ch}^{d}\ket{L_d}=E_d\ket{R_d}$ and $H_{\rm ch}^{d}\ket{R_d}=E_d\ket{L_d}$. Their boundary amplitudes are $b_L=|\braket{1|L_d}|$ and $b_R=|\braket{N|R_d}|$. Both amplitudes are nonzero for the connected chains considered here. After rephasing the localized and external basis states, the exact projection of the full Hamiltonian onto the four retained states takes the form
\begin{equation}
 H_{\rm eff}^{d}=\begin{pmatrix}
 0&J_A b_L&0&0\\
 J_A b_L&0&E_d&0\\
 0&E_d&0&J_B b_R\\
 0&0&J_B b_R&0
 \end{pmatrix}.
 \label{eq:cal_asym_eff}
\end{equation}
This construction uses the isolated disordered channel, rather than the clean edge states. Its usefulness as a dynamical approximation depends on the spectral separation and coupling to the discarded modes. In general $b_L\ne b_R$. The equality of the two effective boundary couplings is necessary for PST in this four-state model: PST implies equal endpoint second spectral moments, namely $\bra{A}(H_{\rm eff}^{d})^2\ket{A}=\bra{B}(H_{\rm eff}^{d})^2\ket{B}$, and the positive couplings then coincide.

\begin{figure*}[t]
\centering
\includegraphics[width=\textwidth]{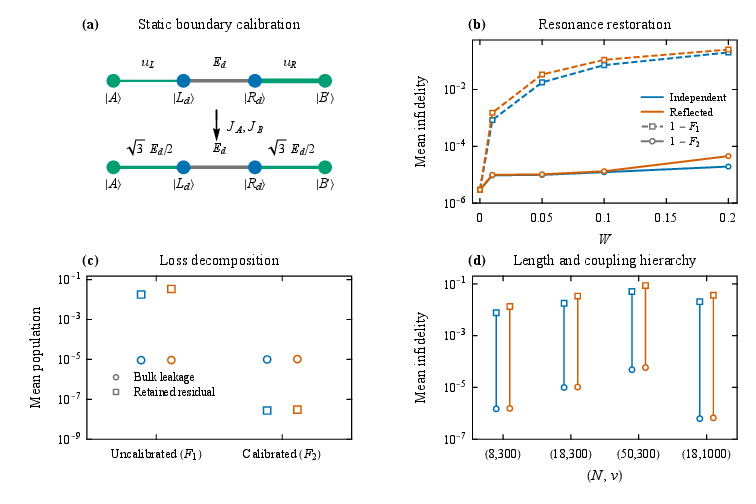}
\caption{Static restoration of the effective resonance under internal-bond disorder. (a) Schematic of the projected four-state chain before and after realization-dependent boundary calibration. The initial effective couplings are $u_L=J_A b_L$ and $u_R=J_B b_R$; calibration sets both to $\sqrt{3}E_d/2$ without changing the channel or its edge-mode coupling $E_d$. The receiver state $\ket{B'}$ denotes the rephased state in the positive-coupling gauge. (b) Mean infidelities of the uncalibrated retimed protocol ($1-F_1$, dashed curves, squares) and analytically calibrated protocol ($1-F_2$, solid curves, circles) versus $W$ for $N=18$ and $v=J_v/J_0=300$. Blue and orange denote independent and reflection-correlated disorder, respectively, throughout panels (b)--(d). (c) Mean bulk leakage (circles) and retained-subspace residual (squares) before and after calibration at $W=0.05$, $N=18$, and $v=300$. The loss decomposition uses the realized edge subspace in each case. (d) Mean infidelities $\langle 1-F_1\rangle$ (squares) and $\langle 1-F_2\rangle$ (circles) for selected pairs $(N,v)$ at $W=0.05$; vertical segments connect the two protocols for each ensemble. The reference case $(18,300)$ at $W=0.05$ uses 1024 realizations per ensemble, while the other nonzero-disorder cases in (b) and (d) use 256. The uncalibrated retiming window is $[0.75t_0,1.25t_0]$, whereas the calibrated time is $t_{\rm cal}=\pi\hbar/E_d$ without imposing the original time or coupling bounds. Lines connecting sampled disorder strengths in (b) are guides to the eye.}
\label{Fig7}
\end{figure*}

Imposing this equality together with the fundamental resonance yields
\begin{equation}
 J_A^{\rm cal}=\frac{\sqrt{3} E_d}{2b_L},\qquad
 J_B^{\rm cal}=\frac{\sqrt{3} E_d}{2b_R},\qquad
 t_{\rm cal}=\frac{\pi\hbar}{E_d}.
 \label{eq:cal_protocol}
\end{equation}
The projected dynamics then gives unit population transfer at $t_{\rm cal}$. The boundary adjustment is illustrated in Fig.~\ref{Fig7}(a). This is an exact statement about the projected Hamiltonian, not a claim of PST in the full chain. The calibration requires knowledge of the realized splitting and boundary amplitudes and independent control of the two external couplings, but no time-dependent modulation during transmission. In principle, the required parameters could be inferred from spectroscopy of the isolated channel and measurements of the boundary spectral weights of the edge-mode pair. The present analysis assumes that these quantities are available and does not address the experimental resources or uncertainties associated with their estimation.

For a generic asymmetric disorder realization, the calibrated microscopic couplings need not be equal. Reflection symmetry is restored within the projected Hamiltonian, but not necessarily in the full chain. In particular, unequal microscopic boundary couplings violate the endpoint second-moment condition required for exact PST in the full system, even though the projected dynamics exhibits unit transfer probability.

\paragraph{Numerical validation.} We compare the uncalibrated fixed-time and retimed probabilities $F_0$ and $F_1$ of the preceding subsection with $F_2=F_B(t_{\rm cal})$ in the calibrated full Hamiltonian and $F_3$, the largest numerically found probability in $[0.75t_{\rm cal},1.25t_{\rm cal}]$. The search for $F_1$ instead uses the window centered on the clean nominal time $t_0$. Thus $F_2$ and $F_3$ are not subject to the original time budget. To quantify the practical limitations, we also consider the illustrative admissibility conditions
\begin{equation}
 0.5\le J_{A,B}^{\rm cal}/J_0\le1.5,\quad
 0.75\le t_{\rm cal}/t_0\le1.25.
 \label{eq:cal_limits}
\end{equation}
We define $F_{\rm bound}=\max(F_1,F_2)$ for admissible realizations and $F_{\rm bound}=F_1$ otherwise. This selection is a calibrated benchmark requiring knowledge of the realized transfer probabilities; it is not an optimization over all boundary couplings satisfying the bounds. The original uncalibrated boundary couplings in our ensembles also satisfy the illustrative coupling interval.

We use the same uniform random draws as in the preceding subsection, considering weak, strong, internal, and external bond disorder with $W=0,0.01,0.05,0.1,0.2$ at $N=18$, $J_v/J_0=300$. The main scan uses 256 samples per nonzero-disorder case, except for the two internal ensembles at $W=0.05$, which use 1024. We also consider internal disorder at $W=0.05,0.1$ for $(N,J_v/J_0)=(8,300),(50,300),(18,1000)$ with 256 samples in each case. For each realization the isolated channel is diagonalized and the full calibrated Hamiltonian is propagated independently. Numerical retiming uses an 801-point initial grid, refinement of up to three sampled local maxima, and inclusion of both endpoints and the window center. Refinement to 3201 points for 32 selected internal-disorder samples at $W=0.1$ changes the Python results for $F_1$ and $F_3$ by less than $10^{-14}$; this is a finite convergence test, not a global optimality certificate.

\begin{table*}[t]
\caption{Static restoration at $N=18$, $J_v/J_0=300$, and $W=0.05$ for the two internal-bond ensembles (1024 samples per row). The admissibility fraction refers to Eq.~\eqref{eq:cal_limits}. All 2048 realizations have $F_2\ge0.999$ before imposing the bounds.}
\label{tab:cal_main}
\begin{ruledtabular}
\begin{tabular}{lcccccc}
Correlation & $\langle F_0\rangle$ & $\langle F_1\rangle$ & $\langle F_2\rangle$ & $\langle F_3\rangle$ & $\langle F_{\rm bound}\rangle$ & Admissible fraction\\
\hline
Independent & 0.97814138 & 0.98218339 & 0.99999004 & 0.99999023 & 0.99682126 & 0.96875\\
Reflection & 0.95874230 & 0.96631261 & 0.99998964 & 0.99998983 & 0.98626773 & 0.89844\\
\end{tabular}
\end{ruledtabular}
\end{table*}
Relative to the uncalibrated retimed protocol, calibration reduces the mean infidelity by factors of approximately 1789 and 3252 for independent and reflection-correlated disorder, respectively (Table~\ref{tab:cal_main}). The improvement persists across the sampled nonzero disorder strengths [Fig.~\ref{Fig7}(b)]. The mean losses at $t_{\rm cal}$ are $9.9610\times10^{-6}$ and $1.0359\times10^{-5}$, with corresponding mean leakage probabilities of $9.9334\times10^{-6}$ and $1.0328\times10^{-5}$ relative to the realized edge subspaces. Thus calibration primarily suppresses residual population within the retained subspace rather than bulk leakage [Fig.~\ref{Fig7}(c)]. Retiming after calibration provides little further improvement. Unconstrained calibration largely eliminates the disparity between the correlation classes, whereas the bounded benchmark retains a disparity because fewer reflection-correlated realizations are admissible. Figure~\ref{Fig7}(d) shows improvement across the other sampled lengths and coupling hierarchies: at $N=50$, $J_v/J_0=300$, and $W=0.05$, the mean calibrated probabilities are approximately $0.999952$ and $0.999941$. At $N=18$, $J_v/J_0=1000$, and the same disorder strength (256 samples), the mean calibrated losses fall to $6.2442\times10^{-7}$ and $6.7210\times10^{-7}$. Increasing the coupling hierarchy is therefore beneficial in these examples after compensation of resonance detuning.

\paragraph{Transfer-phase stability.} For real hopping amplitudes and no on-site terms, the full Hamiltonian anticommutes with the sublattice operator $\Gamma$. Since $H$ is real symmetric and Alice and Bob occupy opposite sublattices, $f^*(t)=-f(t)$, so that the nonzero transfer amplitude is purely imaginary. Chiral symmetry alone does not fix its sign. For positive internal bonds, however, the left singular vector of $T_d$ associated with $E_d$ has alternating signs: this follows by applying the Perron--Frobenius theorem to a shifted, sign-transformed version of the irreducible tridiagonal matrix $T_dT_d^{\mathsf T}$. Denoting the $M$-dimensional singular vectors by $\mathbf{L}_d$ and $\mathbf{R}_d$, the corresponding right singular vector $\mathbf{R}_d=E_dT_d^{-1}\mathbf{L}_d$ has the same alternating sign pattern because $T_d$ is lower bidiagonal with positive diagonal and subdiagonal entries. Thus the product of the signed boundary components $\braket{1|L_d}\braket{N|R_d}$ has sign $s=(-1)^{M-1}$, where $M=N/2$. The physical transfer amplitude in the calibrated effective model is therefore
\begin{equation}
 f_{\rm eff}^{d}(t)=is\sin^3\left(\frac{E_dt}{2\hbar}\right),\qquad
 f_{\rm eff}^{d}(t_{\rm cal})=is.
 \label{eq:cal_transfer_phase}
\end{equation}
The ideal phase correction $\hat{R}_B(\phi_N)$ of Sec.~\ref{sec:model}, with $e^{i\phi_N}=is$, is independent of the disorder realization at fixed $N$. This site-number-dependent phase correction is consistent with the phase rule reported by Tian et al.~\cite{tian2025universal} for several one-dimensional state-transfer protocols. In the present work, we derive this correction directly from the singular-vector structure of the positive-bond channel and examine its stability against coupling to the excluded modes and imperfections in the static boundary calibration.

To test whether coupling to the excluded modes can reverse the transfer phase predicted by Eq.~\eqref{eq:cal_transfer_phase}, we evaluate the signed amplitude $a_N(t)=\mathrm{Re}[-isf(t)]$ for the full calibrated Hamiltonian. In dimensionless units, $\tau=J_0t/\hbar$, the argument of Appendix~\ref{app:projection_bound} gives $|f(t)-f_{\rm eff}^{d}(t)| \leq g\tau\min[1,L(\tau)]$, with $g=\max[J_A^{\rm cal}\sqrt{1-b_L^2}, J_B^{\rm cal}\sqrt{1-b_R^2}]/J_0$, $a_0=3E_d/(2J_0)$, and $\Delta$ equal to the smallest excluded-channel energy magnitude in units of $J_0$. Writing $\tau_{\rm cal}=J_0t_{\rm cal}/\hbar$, the condition $g\tau_{\rm cal}\min[1,L(\tau_{\rm cal})]<1$ is sufficient, though not necessary, to prevent a phase reversal at the prescribed retrieval time.

An independent bound follows by expressing the transfer amplitude in the full-chain eigenbasis as $f(t)=\sum_k w_k e^{-i\lambda_k t/\hbar}$, where $w_k=\braket{B|\varphi_k} \braket{\varphi_k|A}$. The absolute value of the derivative of the signed amplitude is then bounded by $K=\sum_k|w_k\lambda_k|/\hbar$. On a uniform time grid with spacing $h_t$, a lower bound on the signed amplitude throughout the
sampled interval is therefore given by 
\begin{equation}
 \min_{t\in[t_{\min},t_{\max}]}a_N(t)
 \geq \min_j a_N(t_j)-\frac{Kh_t}{2}.
 \label{eq:cal_phase_bound}
\end{equation}
We evaluate this lower bound numerically using 801 points in $[0.75t_{\rm cal},1.25t_{\rm cal}]$. The resulting bound is positive for all 14848 sample entries across the 52 calibration configurations considered here, with a minimum of approximately $0.785$. Thus, no phase reversal occurs within the calibrated retrieval window for the investigated samples, including at the numerically optimized retrieval times. These bounds are evaluated using machine-precision spectral data, rather than certified interval arithmetic; the positive margins are large compared with the numerical discrepancies observed in the independent implementations.

Consequently, for all investigated calibrated samples, the fixed correction $\phi_N$ yields the same average qubit fidelity as realization-dependent phase correction, and Eq.~\eqref{eq:qst_average} applies directly. At $N=18$, $J_v/J_0=300$, and $W=0.05$, the ensemble-averaged qubit fidelities at $t_{\rm cal}$ are approximately $0.99999668$ and $0.99999655$ for independent and reflection-correlated internal disorder, respectively. This phase-stability result is restricted to the investigated positive-bond ensembles and retrieval windows; it does not establish phase stability at arbitrary times or under diagonal disorder.

\begin{figure*}[t]
\centering
\includegraphics[width=\textwidth]{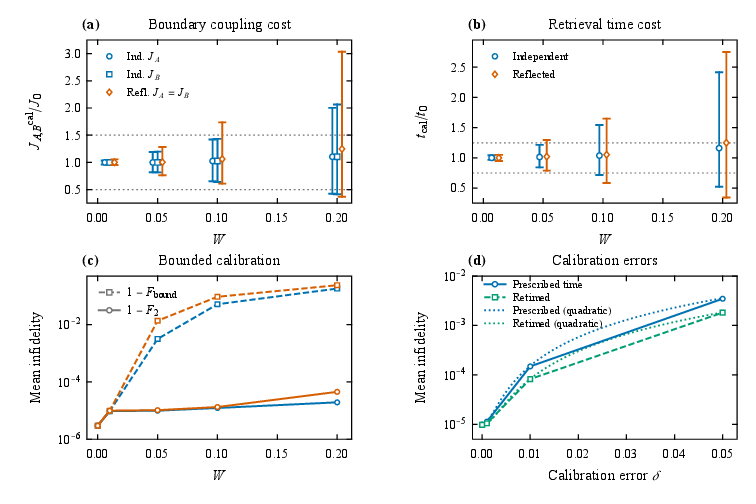}
\caption{Cost and sensitivity of static boundary calibration for internal-bond disorder at $N=18$ and $J_v/J_0=300$. (a) Ensemble means of $J_A^{\rm cal}/J_0$ and $J_B^{\rm cal}/J_0$ and (b) mean retrieval-time ratio $t_{\rm cal}/t_0$, with vertical intervals spanning the fifth to ninety-fifth percentiles. Small horizontal offsets distinguish the series at the same disorder strength. Reflection-correlated disorder gives equal calibrated boundary couplings. Horizontal dotted lines mark the illustrative admissibility bounds in Eq.~\eqref{eq:cal_limits}. (c) Mean infidelities of the bounded selection protocol ($1-F_{\rm bound}$, dashed curves, squares) and the unconstrained analytic calibration ($1-F_2$, solid curves, circles). Blue and orange in (a)--(c) denote independent and reflection-correlated disorder, respectively. Panels (a)--(c) use 256 realizations per nonzero disorder strength, except at $W=0.05$, where 1024 are used per ensemble. (d) Mean infidelity for independent internal-bond disorder at $W=0.05$ (1024 realizations), with additional independent uniform relative errors in the two calibrated external couplings in $[-\delta,\delta]$. Blue circles refer to retrieval at $t_{\rm cal}$ and green squares to numerical retiming in $[0.75t_{\rm cal},1.25t_{\rm cal}]$. The blue and green dotted curves are the leading quadratic estimates $(9\pi^2/16+3)\delta^2/6$ and $(9\pi^2/64+3)\delta^2/6$, respectively, each shifted by the corresponding mean full-chain infidelity at zero calibration error. These are reference estimates rather than exact full-chain predictions. The corresponding reflection-correlated results are nearly indistinguishable and are omitted in (d) for clarity. Lines connecting sampled points in (c) and (d) are guides to the eye.}
\label{Fig8}
\end{figure*}

\paragraph{Control requirements.} The calibration cost is appreciable, as illustrated by the ensemble means and central percentile intervals of the calibrated couplings and retrieval times in Figs.~\ref{Fig8}(a) and \ref{Fig8}(b), respectively. For $W=0.05$ the fifth and ninety-fifth percentiles of $J_A^{\rm cal}/J_0$ are approximately $0.8195,1.1924$ (independent) and $0.7638,1.2845$ (reflection-correlated); the corresponding percentiles of $t_{\rm cal}/t_0$ are $0.8435,1.2159$ and $0.7892,1.2963$. At $W=0.2$ the unconstrained mean $F_2$ remains approximately $0.999981$ and $0.999955$, but only 43.36\% and 35.94\% of the realizations meet Eq.~\eqref{eq:cal_limits}. Consequently, high unconstrained recovery probabilities must not be interpreted as uniformly high performance under bounded controls and a fixed time budget. This distinction is quantified in Fig.~\ref{Fig8}(c), which compares the mean infidelities of the bounded selection and unconstrained calibration protocols.

\paragraph{Sensitivity to calibration errors.} For fixed $E_d$, suppose that the realized external couplings are $J_A^{\rm cal}(1+\epsilon_L)$ and $J_B^{\rm cal}(1+\epsilon_R)$, where $\epsilon_L$ and $\epsilon_R$ are relative calibration errors. Define the common and differential errors $\epsilon_+=(\epsilon_L+\epsilon_R)/2$ and $\epsilon_-=(\epsilon_L-\epsilon_R)/2$. In this analysis, $F_B^{\mathrm{eff}}$ refers to the excitation-transfer fidelity of the disordered four-state Hamiltonian with the additional boundary-calibration errors. At the analytically prescribed time, expansion of the effective dynamics gives
\begin{equation}
 1-F_B^{\mathrm{eff}}(t_{\rm cal})=\frac{9\pi^2}{16}\epsilon_+^2+3\epsilon_-^2+O(\|\boldsymbol\epsilon\|^3).
 \label{eq:cal_error_expansion}
\end{equation}
The derivation of Eq.~\eqref{eq:cal_error_expansion} is presented in Appendix~\ref{app:calibration_errors}. It concerns errors in the boundary couplings alone, with the channel and the prescribed retrieval time held fixed.

If the retrieval time is adjusted to follow the local maximum near $t_{\rm cal}$, the corresponding effective infidelity becomes
\begin{equation}
    1-F_B^{\mathrm{eff}}(t_{\rm peak})=
    \frac{9\pi^2}{64}\epsilon_+^2
    +3\epsilon_-^2+O(\|\boldsymbol\epsilon\|^3),
    \label{eq:cal_error_retimed}
\end{equation}
as derived in Appendix~\ref{app:calibration_errors}. Thus, retiming reduces the leading contribution associated with the common calibration error by a factor of four, while leaving the quadratic contribution of the differential error unchanged.

For independent uniform errors $\epsilon_{L,R}\in[-\delta,\delta]$, the leading mean effective losses at the prescribed and retimed retrieval times are $(9\pi^2/16+3)\delta^2/6$ and $(9\pi^2/64+3)\delta^2/6$, respectively. We test this dependence in the full chain by imposing additional independent relative errors after calibration, using separate random columns of the same draw table. Figure~\ref{Fig8}(d) compares the prescribed-time and retimed mean infidelities with their respective leading quadratic estimates, shifted by the corresponding zero-error mean full-chain infidelities. These curves provide reference estimates rather than exact full-chain predictions. Small deviations from the quadratic estimates are also expected because the finite ensemble does not exactly reproduce the second moments of the underlying uniform error distribution. At $N=18$, $J_v/J_0=300$, $W=0.05$ and 1024 samples per ensemble, the mean probabilities at the calibrated time for $\delta=0.01$ are 0.99985127 (independent internal disorder) and 0.99985088 (reflection-correlated). For $\delta=0.05$ they decrease to 0.99652723 and 0.99652687; numerical retiming improves them to 0.99817659 and 0.99817643. Only approximately 16\% of the samples meet the threshold 0.999 at the prescribed time for the latter calibration error.

The same fixed phase correction also remains valid for the tested additional relative errors in the calibrated boundary couplings. The numerically evaluated lower bound in Eq.~\eqref{eq:cal_phase_bound} is positive for all 8192 sample entries across the eight error ensembles, with a minimum of approximately $0.699$, indicating that the signed transfer amplitude remains positive throughout the calibrated retrieval window. For independent internal disorder at $W=0.05$ and $\delta=0.05$, the corresponding ensemble-averaged qubit fidelities are approximately $0.998842$ at the prescribed retrieval time and $0.999392$ after retiming.

Static calibration thus compensates resonance detuning at the cost of additional boundary-control and timing precision.

\section{Conclusions}\label{sec:conclusions}

We have developed a resonance-based framework for autonomous quantum state transfer through a finite SSH channel. The effective four-state Hamiltonian, derived from the exact finite-size spectrum, yields necessary and sufficient PST conditions, an arithmetic classification of PST and PGST, and analytical transfer maxima and curvatures. At fixed effective boundary coupling, the fundamental resonance minimizes the PST time and realizes the four-site Christandl coupling configuration within the projected subspace.

For $N=18$ and $J_v/J_0=300$, resonance-guided local optimization yields a transfer probability exceeding $0.999997$ at $\tau\simeq3.26$. For a threshold of $0.99$, the earliest identified crossing occurs in approximately one-quarter of the time for the uniform reference channel, within the investigated domains and a common upper bound on individual couplings, not an equal total coupling budget. Along the fundamental resonance, an asymptotically length-independent transfer time at fixed dimerization requires exponentially increasing internal couplings. At fixed length, the full-chain infidelity has an asymptotic upper bound of order $O(v^{-2-4/N})$, rather than a universal power law for the actual infidelity. Faster transfer must also be balanced against reduced timing tolerance.

Reflection-correlated internal-bond disorder can degrade resonant transfer more strongly than independent disorder by enhancing fluctuations of the edge-mode splitting, despite preserving chiral and reflection symmetries. The small edge-subspace deformation and leakage indicate that loss of spectral synchronization within the retained subspace dominates the degradation in the investigated regime.

Realization-dependent static calibration of the two external couplings restores the effective resonance without altering internal bonds or requiring time-dependent control during transmission. At $N=18$, $J_v/J_0=300$, and $W=0.05$, unconstrained calibration reduces the mean infidelity by more than three orders of magnitude relative to the uncalibrated retimed protocol and yields ensemble-averaged qubit fidelities exceeding $0.999996$ in both correlation classes, with a fixed phase correction determined solely by the channel length. Numerical tests also support phase stability under the calibration errors investigated here. This recovery requires channel characterization, sufficient coupling and timing flexibility, and control precision. It represents active static disorder compensation rather than passive topological protection. Our fidelities characterize coherent unitary dynamics under static imperfections; experimental performance also depends on coherence times and control capabilities. Extensions to multipartite transfer, symmetry-breaking perturbations, and time-dependent disorder remain open.

\begin{acknowledgments}
 R. Vieira acknowledges support from the Fundação de Amparo à Pesquisa e Inovação do Estado de Santa Catarina (FAPESC), Edital 25/2025.
\end{acknowledgments}

\section*{Data Availability}

The data and numerical codes supporting the findings of this study are available from the corresponding author upon reasonable request.

\section*{Conflicts of Interest}

The authors declare no conflict of interest.

\section*{AI Use Disclosure}

The main numerical results reported in this work were independently cross-checked using Wolfram Mathematica and Python, yielding consistent results within the numerical accuracy of the respective implementations. ChatGPT (OpenAI, GPT-6.2) was used to assist in manuscript preparation and revision, mathematical derivations, consistency checks and their interpretation, and the development of numerical validation routines. The authors directed the use of these tools, reviewed and validated the resulting material, and take full responsibility for the scientific content and conclusions of the manuscript.

\renewcommand{\appendixname}{APPENDIX}
\appendix

\section{Finite-chain spectral solution}\label{app:ssh_spectrum}

Let $P_M(z)=\det(zI_{2M}-H_0)$ denote the characteristic polynomial of a channel with $M$ unit cells. The block form in Eq.~\eqref{eq:ssh_block} gives $P_M(z)=\det(z^2 I_M-T^\dagger T)$, including $z=0$ by polynomial continuity. The matrix $T^\dagger T$ has diagonal entries $J_w^2+J_v^2$ except for its last entry, $J_w^2$, and off-diagonal entries $J_wJ_v$. Expanding the tridiagonal determinant from its first row yields, for $M\geq2$,
\begin{equation}
    P_M(z)=(z^2-J_w^2-J_v^2)P_{M-1}(z)-(J_wJ_v)^2P_{M-2}(z),
    \label{eq:ssh_char_recurrence}
\end{equation}
with $P_0(z)=1$ and $P_1(z)=z^2-J_w^2$. We introduce the dimensionless parameters
\begin{equation}
    x=\frac{z^2-J_w^2-J_v^2}{2J_wJ_v},
    \qquad
    a=\frac{J_v}{J_w}.
    \label{eq:ssh_x_a}
\end{equation}
The recurrence in Eq.~\eqref{eq:ssh_char_recurrence} can then be solved in terms of the Chebyshev polynomials of the second kind, $U_m(x)$, yielding
\begin{equation}
    P_M(z)=(J_wJ_v)^M
    \left[U_M(x)+aU_{M-1}(x)\right].
    \label{eq:ssh_char_chebyshev}
\end{equation}
The eigenenergies are therefore determined by the roots of
\begin{equation}
    U_M(x)+aU_{M-1}(x)=0.
    \label{eq:ssh_secular}
\end{equation}
For $x=\cos k$, with $0<k<\pi$, this equation reduces to the standard finite-chain quantization condition \cite{coutant2020robustness},
\begin{equation}
    \sin[(M+1)k]+a\sin(Mk)=0,
    \label{eq:ssh_bulk_quantization}
\end{equation}
and the corresponding eigenenergies are
\begin{equation}
    z_\pm(k)=\pm\sqrt{
    J_w^2+J_v^2+2J_wJ_v\cos k}.
    \label{eq:ssh_bulk_dispersion}
\end{equation}
The endpoints $k=0,\pi$ must be treated through Eq.~\eqref{eq:ssh_secular}, since the trigonometric representation of $U_M$ involves division by $\sin k$.

For the hyperbolic root $x=-\cosh\eta$, the identity $U_m(-\cosh\eta)=(-1)^m\sinh[(m+1)\eta]/\sinh\eta$ reduces Eq.~\eqref{eq:ssh_secular} to Eq.~\eqref{eq:ssh_hyperbolic_quantization}. The monotonicity of its right-hand side follows from the strict increase of $y\coth y$ for $y>0$: the logarithmic derivative is $(M+1)\coth[(M+1)\eta]-M\coth(M\eta)>0$. The limiting ratio at $\eta\to0^+$ is $(M+1)/M$, giving Eq.~\eqref{eq:ssh_edge_threshold}.

The localized states of Eq.~\eqref{eq:ssh_localized_states} can be verified directly by applying $T^\dagger$ to the odd-sublattice vector and $T$ to the even-sublattice vector. For the odd-sublattice vector, the required identity for $1\leq j<M$ is
\begin{equation}
\begin{split}
&J_w\sinh[(M+1-j)\eta]
-J_v\sinh[(M-j)\eta]\\
&\qquad=E\sinh(j\eta),
\end{split}
\end{equation}
which follows from Eqs.~\eqref{eq:ssh_hyperbolic_quantization} and \eqref{eq:ssh_edge_energy_exact}. The same relation holds at $j=M$ because the second term vanishes. The other sublattice follows by reversing the cell indices. This establishes the two coupled localized states used in the projected Hamiltonian.

\section{Effective four-state propagator}\label{app:effective_propagator}

The reflection symmetry of Eq.~\eqref{eq:eff_hamiltonian} permits a further reduction into two independent parity sectors. We introduce the states
\begin{equation}
    \ket{X_p}=\frac{\ket{A}+p\ket{B'}}{\sqrt{2}},
    \qquad
    \ket{Y_p}=\frac{\ket{L}+p\ket{R}}{\sqrt{2}},
    \label{eq:eff_parity_basis}
\end{equation}
with $p=\pm1$. The Hamiltonian in each sector is then
\begin{equation}
    H_p=\begin{pmatrix}0&u\\u&pE\end{pmatrix}.
    \label{eq:eff_parity_block}
\end{equation}
The eigenvalues of these blocks are given in Eq.~\eqref{eq:eff_eigenvalues}. In the parity basis, the normalized eigenstates can be written as
\begin{equation}
    \ket{\lambda_{p,\nu}}=
    \frac{u\ket{X_p}+\lambda_{p,\nu}\ket{Y_p}}
         {\sqrt{u^2+\lambda_{p,\nu}^2}}.
    \label{eq:eff_eigenvectors}
\end{equation}

The corresponding propagator in each parity sector follows from the identity $(H_p-pEI_2/2)^2=\kappa^2 I_2/4$. We obtain
\begin{equation}
\begin{aligned}
    U_p(t)=e^{-ipEt/(2\hbar)}\bigg[&
    \cos\left(\frac{\kappa t}{2\hbar}\right)I_2\\
    &-\frac{2i}{\kappa}\sin\left(\frac{\kappa t}{2\hbar}\right)
    \left(H_p-\frac{pE}{2}I_2\right)\bigg].
\end{aligned}
    \label{eq:eff_parity_propagator}
\end{equation}
For the initial state $\ket{A}=(\ket{X_+}+\ket{X_-})/\sqrt{2}$, the amplitudes in the retained basis are readily obtained. Defining $X=Et/(2\hbar)$ and $Y=\kappa t/(2\hbar)$, we find
\begin{equation}
\begin{aligned}
    c_A(t)&=\cos X\cos Y+\frac{E}{\kappa}\sin X\sin Y,\\
    c_L(t)&=-i\frac{2u}{\kappa}\cos X\sin Y,\\
    c_R(t)&=-\frac{2u}{\kappa}\sin X\sin Y,\\
    c_{B'}(t)&=-i\left(\sin X\cos Y
              -\frac{E}{\kappa}\cos X\sin Y\right).
\end{aligned}
    \label{eq:eff_amplitudes}
\end{equation}

\section{Bound on the full-chain infidelity}\label{app:projection_bound}

In dimensionless units, write $h=H/J_0$, $p(\tau)=P\ket{\psi(\tau)}$, $q(\tau)=Q\ket{\psi(\tau)}$, $A=PhP$, $D=QhQ$, and $G=QhP$. Here $A$ and $D$ are understood as operators on the retained and excluded subspaces, respectively, and all operator norms are spectral norms. For an excitation initially at Alice, $q(0)=0$. The excluded block consists of the remaining isolated-channel modes. To establish a lower bound on their energy magnitudes, note that $T^\dagger T=C-J_v^2\mathbf{e}_M\mathbf{e}_M^\dagger$, where $\mathbf{e}_M$ is the last canonical basis vector in $\mathbb{C}^M$ and $C$ is the tridiagonal Toeplitz matrix with diagonal entries $J_w^2+J_v^2$ and off-diagonal entries $J_wJ_v$. All eigenvalues of $C$ are greater than $(J_v-J_w)^2$. By eigenvalue interlacing for a rank-one perturbation, at most one eigenvalue of $T^\dagger T$ can lie below this threshold. In the hyperbolic regime, this eigenvalue is $E^2$, corresponding to the retained edge-mode pair. Consequently, the spectral distance of the excluded block from zero is at least $\Delta=v(1-r)$ in dimensionless units. Thus $D$ is invertible on the excluded subspace and $\|D^{-1}\|_2\leq1/\Delta$. Let $g=\|G\|_2=\sqrt{1-b^2}$ and $a_0=\|A\|_2$. The projected Schr\"odinger equations are $i\partial_\tau p=Ap+G^\dagger q$ and $i\partial_\tau q=Dq+Gp$. Duhamel's formula gives
\begin{equation}
 q(\tau)=-i\int_0^\tau e^{-iD(\tau-s)}G p(s)\,ds,
\end{equation}
Integration by parts yields
\begin{equation}
\begin{split}
 q(\tau)={}&-D^{-1}\big[G p(\tau)-e^{-iD\tau}G p(0)\big]\\
 &+D^{-1}\int_0^\tau e^{-iD(\tau-s)}G\partial_s p(s)\,ds.
\end{split}
\end{equation}
Since $\|p\|,\|q\|\leq1$ and $\|\partial_s p\|\leq a_0+g$, we obtain the uniform estimate
\begin{equation}
 \|q(s)\|\leq L(\tau)\equiv
 \frac{g}{\Delta}\left[2+\tau(a_0+g)\right],\quad 0\leq s\leq\tau.
 \label{eq:scale_leak_bound}
\end{equation}
For the retained component, a second application of Duhamel's formula gives
\begin{equation}
 p(\tau)-e^{-iA\tau}p(0)=-i\int_0^\tau e^{-iA(\tau-s)}G^\dagger q(s)\,ds.
\end{equation}
Using Eq.~\eqref{eq:scale_leak_bound} inside the integral, we obtain $\|p(\tau)-e^{-iA\tau}p(0)\|\leq g\tau L(\tau)$.
At $\tau=\tau_{\rm res}$, $e^{-iA\tau}p(0)$ is proportional to $\ket B$. With $P_B=\ket B\bra B$, orthogonality of the retained and excluded components then implies
\begin{equation}
\begin{split}
1-F_B^{\rm full}(\tau_{\rm res})
&=\|q(\tau_{\rm res})\|^2+\|(P-P_B)p(\tau_{\rm res})\|^2\\
&\leq L(\tau_{\rm res})^2[1+g^2\tau_{\rm res}^2],
\end{split}
\end{equation}
which proves Eq.~\eqref{eq:scale_loss_bound}.

\section{Expansion in the boundary-calibration errors}\label{app:calibration_errors}

We consider the calibrated four-state Hamiltonian in Eq.~\eqref{eq:cal_asym_eff}, with fixed $E_d$, dimensionless time $E_dt/\hbar$, and positive effective boundary couplings $\sqrt{3}E_d(1+\epsilon_L)/2$ and $\sqrt{3}E_d(1+\epsilon_R)/2$. The common and differential errors are defined in Sec.~\ref{sec:static_restoration}. We evaluate the transfer at the prescribed dimensionless time $\pi$.

For a purely common error ($\epsilon_-=0$), the dimensionless frequency ratio becomes $\rho=\sqrt{1+3(1+\epsilon_+)^2}$. At $E_dt/\hbar=\pi$, Eq.~\eqref{eq:eff_universal_fidelity} gives $F_B^{\mathrm{eff}}=\cos^2(\pi\rho/2)$. Since $\rho=2+3\epsilon_+/2+O(\epsilon_+^2)$, the leading infidelity is $9\pi^2\epsilon_+^2/16$.

For a purely differential error ($\epsilon_+=0$), let $h=H_{\rm eff}^{d}/E_d$ at calibration and $V=\partial h(\epsilon_-)/\partial\epsilon_-|_0$, where $h(\epsilon_-)=h+\epsilon_- V$. In the positive-coupling gauge the perturbation is
\begin{equation}
 V=\frac{\sqrt{3}}{2}
 \begin{pmatrix}
 0&1&0&0\\
 1&0&0&0\\
 0&0&0&-1\\
 0&0&-1&0
 \end{pmatrix}.
\end{equation}
The unperturbed eigenvalues are $\pm1/2,\pm3/2$. Because reflection maps $\epsilon_-$ to $-\epsilon_-$ and the spectrum is simple at calibration, each eigenvalue is an even function of $\epsilon_-$ near zero. At the prescribed time, spectral interpolation gives the unperturbed propagator
\begin{equation}
 U_0=e^{-i\pi h}=\frac{i}{3}(-7h+4h^3).
\end{equation}
The spectral interpolation coefficients do not change to first order in $\epsilon_-$. Consequently,
\begin{equation}
 \left.\frac{\partial U}{\partial\epsilon_-}\right|_0
 =\frac{i}{3}[-7V+4(h^2V+hVh+Vh^2)].
\end{equation}
Acting on $\ket A$, this derivative yields $i\sqrt{3}\ket L$ in the positive-coupling gauge. Since $U_0\ket A=i\ket{B'}$, the leading population outside the receiver is $3\epsilon_-^2$. Reflection and reciprocity make the transfer probability even in $\epsilon_-$ also at fixed nonzero $\epsilon_+$, excluding a mixed quadratic term. Combining the two contributions establishes Eq.~\eqref{eq:cal_error_expansion}. This derivation assumes a fixed channel and a fixed retrieval time.

To account for retiming, we introduce the dimensionless timing deviation $\Delta x=E_d(t-t_{\rm cal})/\hbar$. For a common calibration error, $\delta\rho=3\epsilon_+/2+O(\epsilon_+^2)$. Substituting this expression into Eq.~\eqref{eq:res_joint_loss} and including the differential-error contribution derived above yields
\begin{align}
    1-F_B^{\mathrm{eff}}(t)
    ={}&\frac{3}{4}(\Delta x)^2
    +\frac{9\pi}{8}\Delta x\,\epsilon_+
    \nonumber\\
    &+\frac{9\pi^2}{16}\epsilon_+^2
    +3\epsilon_-^2+O(\zeta^3),
    \label{eq:cal_error_joint}
\end{align}
where $\zeta=|\Delta x|+\|\boldsymbol\epsilon\|$. Reflection and reciprocity exclude quadratic cross terms involving $\epsilon_-$. Minimizing the quadratic expression with respect to $\Delta x$ gives
\begin{equation}
    \Delta x_{\rm peak}=-\frac{3\pi}{4}\epsilon_+
    +O(\|\boldsymbol\epsilon\|^2).
\end{equation}
Substitution into Eq.~\eqref{eq:cal_error_joint} establishes Eq.~\eqref{eq:cal_error_retimed}. Hence, retiming partially compensates for the spectral detuning induced by the common error but cannot remove the leading loss associated with the asymmetry of the effective boundary couplings.


\begin{thebibliography}{200}

\bibitem{kimble2008the} H. Kimble, ``The quantum internet,'' \href{https://doi.org/10.1038/nature07127}{Nature \textbf{453}, 1023–1030 (2008)}.

\bibitem{nielsen2010quantum} M. A. Nielsen and I. L. Chuang, \textit{Quantum Computation and Quantum Information},
10th Anniversary Edition (Cambridge University Press, Cambridge, \href{https://doi.org/10.1017/CBO9780511976667}{2010}).

\bibitem{bennett1993teleporting} C. H. Bennett, G. Brassard, C. Cr\'{e}peau, R. Jozsa, A. Peres, and W. K. Wootters, ``Teleporting an unknown quantum state via dual classical and Einstein-Podolsky-Rosen channels,'' \href{https://doi.org/10.1103/PhysRevLett.70.1895}{Phys. Rev. Lett. \textbf{70}, 1895 (1993)}.

\bibitem{bennett1996concentrating} C. H. Bennett, H. J. Bernstein, S. Popescu, and B. Schumacher, ``Concentrating partial entanglement by local operations,'' \href{https://doi.org/10.1103/PhysRevA.53.2046}{Phys. Rev. A \textbf{53}, 2046 (1996)}.

\bibitem{cirac1997quantum} J. I. Cirac, P. Zoller, H. J. Kimble, and H. Mabuchi, ``Quantum State Transfer and Entanglement Distribution among Distant Nodes in a Quantum Network,'' \href{https://doi.org/10.1103/PhysRevLett.78.3221}{Phys. Rev. Lett. \textbf{78}, 3221 (1997)}.

\bibitem{bose2003quantum} S. Bose, ``Quantum Communication through an Unmodulated Spin Chain,'' \href{https://doi.org/10.1103/PhysRevLett.91.207901}{Phys. Rev. Lett. \textbf{91}, 207901 (2003)}.

\bibitem{bennett2000quantum} C. H. Bennett and D. P. DiVincenzo, ``Quantum information and computation,'' \href{https://doi.org/10.1038/35005001}{Nature \textbf{404}, 247 (2000)}.

\bibitem{farhi1998quantum} E. Farhi and S. Gutmann, ``Quantum computation and decision trees,'' \href{https://doi.org/10.1103/PhysRevA.58.915} {Phys. Rev. A \textbf{58}, 915 (1998)}.

\bibitem{christandl2004perfect} M. Christandl, N. Datta, A. Ekert, and A. J. Landahl, ``Perfect State Transfer in Quantum Spin Networks,'' \href{https://doi.org/10.1103/PhysRevLett.92.187902}{Phys. Rev. Lett. \textbf{92}, 187902 (2004)}.

\bibitem{christandl2005perfect} M. Christandl, N. Datta, T. C. Dorlas, A. Ekert, A. Kay, and A. J. Landahl, ``Perfect transfer of arbitrary states in quantum spin networks,'' \href{https://doi.org/10.1103/PhysRevA.71.032312}{Phys. Rev. A \textbf{71}, 032312 (2005)}.

\bibitem{karbach2005spin} P. Karbach and J. Stolze, ``Spin chains as perfect quantum state mirrors,'' \href{https://doi.org/10.1103/PhysRevA.72.030301}{Phys. Rev. A \textbf{72}, 030301(R) (2005)}.

\bibitem{vinet2012construct} L. Vinet and A. Zhedanov, ``How to construct spin chains with perfect state transfer,'' \href{https://doi.org/10.1103/PhysRevA.85.012323}{Phys. Rev. A \textbf{85}, 012323 (2012)}.

\bibitem{godsil2012number} C. Godsil, S. Kirkland, S. Severini, and J. Smith, ``Number-Theoretic Nature of Communication in Quantum Spin Systems,'' \href{https://doi.org/10.1103/PhysRevLett.109.050502}{Phys. Rev. Lett. \textbf{109}, 050502 (2012)}.

\bibitem{vinet2012almost} L. Vinet and A. Zhedanov, ``Almost perfect state transfer in quantum spin chains,'' \href{https://doi.org/10.1103/PhysRevA.86.052319}{Phys. Rev. A \textbf{86}, 052319 (2012)}.

\bibitem{wojcik2005unmodulated} A. W\'ojcik, T. {\L}uczak, P. Kurzy\'nski, A. Grudka, T. Gdala, and M. Bednarska, ``Unmodulated spin chains as universal quantum wires,'' \href{https://doi.org/10.1103/PhysRevA.72.034303}{Phys. Rev. A \textbf{72}, 034303 (2005)}.

\bibitem{banchi2010optimal} L. Banchi, T. J. G. Apollaro, A. Cuccoli, R. Vaia, and P. Verrucchi, ``Optimal dynamics for quantum-state and entanglement transfer through homogeneous quantum systems,'' \href{https://doi.org/10.1103/PhysRevA.82.052321}{Phys. Rev. A \textbf{82}, 052321 (2010)}.

\bibitem{apollaro2012fidelity} T. J. G. Apollaro, L. Banchi, A. Cuccoli, R. Vaia, and P. Verrucchi, ``99\%-fidelity ballistic quantum-state transfer through long uniform channels,'' \href{https://doi.org/10.1103/PhysRevA.85.052319}{Phys. Rev. A \textbf{85}, 052319 (2012)}.

\bibitem{bruderer2012exploiting} M. Bruderer, K. Franke, S. Ragg, W. Belzig, and D. Obreschkow, ``Exploiting boundary states of imperfect spin chains for high-fidelity state transfer,'' \href{https://doi.org/10.1103/PhysRevA.85.022312}{Phys. Rev. A \textbf{85}, 022312 (2012)}.

\bibitem{lorenzo2013quantum} S. Lorenzo, T. J. G. Apollaro, A. Sindona, and F. Plastina, ``Quantum-state transfer via resonant tunneling through local-field-induced barriers,'' \href{https://doi.org/10.1103/PhysRevA.87.042313}{Phys. Rev. A \textbf{87}, 042313 (2013)}.

\bibitem{subrahmanyam2004entanglement} V. Subrahmanyam, ``Entanglement dynamics and quantum-state transport in spin chains,'' \href{https://doi.org/10.1103/PhysRevA.69.034304}{Phys. Rev. A \textbf{69}, 034304 (2004)}.

\bibitem{lorenz2014transferring} P. Lorenz and J. Stolze, ``Transferring entangled states through spin chains by boundary-state multiplets,'' \href{https://doi.org/10.1103/PhysRevA.90.044301}{Phys. Rev. A \textbf{90}, 044301 (2014)}.

\bibitem{lorenzo2015transfer} S. Lorenzo, T. J. G. Apollaro, S. Paganelli, G. M. Palma, and F. Plastina, ``Transfer of arbitrary two-qubit states via a spin chain,'' \href{https://doi.org/10.1103/PhysRevA.91.042321}{Phys. Rev. A \textbf{91}, 042321 (2015)}.

\bibitem{vieira2018almost} R. Vieira and G. Rigolin, ``Almost perfect transport of an entangled two-qubit state through a spin chain,'' \href{https://www.sciencedirect.com/science/article/pii/S0375960118307710}{Phys. Lett. A \textbf{382}, 2586 (2018)}.

\bibitem{vieira2020almost} R. Vieira and G. Rigolin, ``Almost perfect transmission of multipartite entanglement through disordered and noisy spin chains,'' \href{https://doi.org/10.1016/j.physleta.2020.126536}{Phys. Lett. A \textbf{384}, 126536 (2020)}.

\bibitem{petrosyan2010state} D. Petrosyan, G. M. Nikolopoulos, and P. Lambropoulos, ``State transfer in static and dynamic spin chains with disorder,'' \href{https://doi.org/10.1103/PhysRevA.81.042307}{Phys. Rev. A \textbf{81}, 042307 (2010)}.

\bibitem{zwick2011robustness} A. Zwick, G. A. \'Alvarez, J. Stolze, and O. Osenda, ``Robustness of spin-coupling distributions for perfect quantum state transfer,'' \href{https://doi.org/10.1103/PhysRevA.84.022311}{Phys. Rev. A \textbf{84}, 022311 (2011)}.

\bibitem{zwick2012spin} A. Zwick, G. A. \'Alvarez, J. Stolze, and O. Osenda, ``Spin chains for robust state transfer: Modified boundary couplings versus completely engineered chains,'' \href{https://doi.org/10.1103/PhysRevA.85.012318}{Phys. Rev. A \textbf{85}, 012318 (2012)}.

\bibitem{vieira2019robust} R. Vieira and G. Rigolin, ``Robust and efficient transport of two-qubit entanglement via disordered spin chains,'' \href{https://doi.org/10.1007/s11128-019-2254-1}{Quantum Inf. Process. \textbf{18}, 135 (2019)}.

\bibitem{keele2022combating} C. Keele and A. Kay, ``Combating the effects of disorder in quantum state transfer,'' \href{https://doi.org/10.1103/PhysRevA.105.032612}{Phys. Rev. A \textbf{105}, 032612 (2022)}.

\bibitem{su1979solitons} W. P. Su, J. R. Schrieffer, and A. J. Heeger, ``Solitons in Polyacetylene,'' \href{https://doi.org/10.1103/PhysRevLett.42.1698}{Phys. Rev. Lett. \textbf{42}, 1698 (1979)}.

\bibitem{su1980soliton} W. P. Su, J. R. Schrieffer, and A. J. Heeger, ``Soliton excitations in polyacetylene,'' \href{https://doi.org/10.1103/PhysRevB.22.2099}{Phys. Rev. B \textbf{22}, 2099 (1980)}.

\bibitem{ryu2002topological} S. Ryu and Y. Hatsugai, ``Topological Origin of Zero-Energy Edge States in Particle-Hole Symmetric Systems,'' \href{https://doi.org/10.1103/PhysRevLett.89.077002}{Phys. Rev. Lett. \textbf{89}, 077002 (2002)}.

\bibitem{sirker2014boundary} J. Sirker, M. Maiti, N. P. Konstantinidis, and N. Sedlmayr, ``Boundary fidelity and entanglement in the symmetry protected topological phase of the SSH model,'' \href{https://doi.org/10.1088/1742-5468/2014/10/P10032}{J. Stat. Mech. (2014) P10032}.

\bibitem{huo2008peierls} M. X. Huo, Y. Li, Z. Song, and C. P. Sun, ``The Peierls distorted chain as a quantum data bus for quantum state transfer,'' \href{https://doi.org/10.1209/0295-5075/84/30004}{EPL \textbf{84}, 30004 (2008)}.

\bibitem{lang2017topological} N. Lang and H. P. B\"uchler, ``Topological networks for quantum communication between distant qubits,'' \href{https://doi.org/10.1038/s41534-017-0047-x}{npj Quantum Inf. \textbf{3}, 47 (2017)}.

\bibitem{mei2018robust} F. Mei, G. Chen, L. Tian, S.-L. Zhu, and S. Jia, ``Robust quantum state transfer via topological edge states in superconducting qubit chains,'' \href{https://doi.org/10.1103/PhysRevA.98.012331}{Phys. Rev. A \textbf{98}, 012331 (2018)}.

\bibitem{dangelis2020fast} F. M. D'Angelis, F. A. Pinheiro, D. Gu\'ery-Odelin, S. Longhi, and F. Impens, ``Fast and robust quantum state transfer in a topological Su-Schrieffer-Heeger chain with next-to-nearest-neighbor interactions,'' \href{https://doi.org/10.1103/PhysRevResearch.2.033475}{Phys. Rev. Research \textbf{2}, 033475 (2020)}.

\bibitem{palaiodimopoulos2021fast} N. E. Palaiodimopoulos, I. Brouzos, F. K. Diakonos, and G. Theocharis, ``Fast and robust quantum state transfer via a topological chain,'' \href{https://doi.org/10.1103/PhysRevA.103.052409}{Phys. Rev. A \textbf{103}, 052409 (2021)}.

\bibitem{vieira2026parrondo} R. Vieira and E. P. M. Amorim, ``Parrondo-type enhancement of quantum-state transfer in spin chains,'' \href{https://doi.org/10.1007/s44464-026-00034-8} {Discover Quantum Sci. \textbf{2}, 31 (2026)}.

\bibitem{wang2022arbitrary} C. Wang, L. Li, J. Gong, and Y.-x. Liu, ``Arbitrary entangled state transfer via a topological qubit chain,'' \href{https://doi.org/10.1103/PhysRevA.106.052411}{Phys. Rev. A \textbf{106}, 052411 (2022)}.

\bibitem{hao2025topological} X. Z. Hao, X. Y. Zhang, and X. X. Yi, ``Topological quantum state transfer beyond the single-excitation assumption,'' \href{https://doi.org/10.1103/PhysRevA.111.032417}{Phys. Rev. A \textbf{111}, 032417 (2025)}.

\bibitem{li2025topological} K. Z. Li, J. Z. Tian, and L. T. Xiao, ``Topological quantum state transfer via resonant adiabatic passage,'' \href{https://doi.org/10.1103/PhysRevA.111.022403}{Phys. Rev. A \textbf{111}, 022403 (2025)}.

\bibitem{klauck2021photonic} F. Klauck, M. Heinrich, and A. Szameit, ``Photonic two-particle quantum walks in Su--Schrieffer--Heeger lattices,'' \href{https://doi.org/10.1364/PRJ.409005}{Photonics Res. \textbf{9}, A1 (2021)}.

\bibitem{english2026topologically} L. Q. English, A. Halchenko, and F. Palmero, ``Topologically protected spatially localized modes: An easy experimental realization of the Su--Schrieffer--Heeger model,'' \href{https://doi.org/10.1016/j.physb.2026.418616}{Physica B \textbf{734}, 418616 (2026)}.

\bibitem{estarellas2017robust} M. P. Estarellas, I. D'Amico, and T. P. Spiller, ``Robust quantum entanglement generation and generation-plus-storage protocols with spin chains,'' \href{https://doi.org/10.1103/PhysRevA.95.042335}{Phys. Rev. A \textbf{95}, 042335 (2017)}.

\bibitem{coutant2020robustness} A. Coutant, V. Achilleos, O. Richoux, G. Theocharis, and V. Pagneux, ``Robustness of topological corner modes against disorder with application to acoustic networks,'' \href{https://doi.org/10.1103/PhysRevB.102.214204}{Phys. Rev. B \textbf{102}, 214204 (2020)}.

\bibitem{zurita2023fast} J. Zurita, C. E. Creffield, and G. Platero, ``Fast quantum transfer mediated by topological domain walls,'' \href{https://doi.org/10.22331/q-2023-06-22-1043}{Quantum \textbf{7}, 1043 (2023)}.

\bibitem{serra2025perfect} P. Serra, A. Ferr\'on, and O. Osenda, ``Perfect, pretty good and optimised quantum state transfer in transmon qubit chains,'' \href{https://doi.org/10.1016/j.physleta.2025.130817}{Phys. Lett. A \textbf{556}, 130817 (2025)}.

\bibitem{moragues2026anisotropic} L. Moragues, D. S. Acosta Coden, O. Osenda, and A. Ferr\'on, ``Anisotropic Heisenberg Su-Schrieffer-Heeger spin chain as a quantum channel,'' \href{https://doi.org/10.1016/j.physleta.2025.131273}{Phys. Lett. A \textbf{571}, 131273 (2026)}.

\bibitem{chang2026short} Y.-H. Chang, N. D. Rivera Torres, S. Figueroa Manrique, R. A. Robles Robles, V. C. Silalahi, C.-S. Wu, G. Wang, G. Marcucci, L. Pilozzi, C. Conti, R.-K. Lee, and W. Kuo, ``Short and Length-Independent Group Delay Supported by Topological Edge States in Finite-Size Su--Schrieffer--Heeger Chains,'' \href{https://doi.org/10.1002/admt.71384}{Adv. Mater. Technol., e71384 (2026)}.

\bibitem{asboth2016short} J. K. Asb\'oth, L. Oroszl\'any, and A. P\'alyi, \textit{A Short Course on Topological Insulators: Band Structure and Edge States in One and Two Dimensions} (Springer, Cham,
\href{https://doi.org/10.1007/978-3-319-25607-8}{2016}).

\bibitem{kvande2023finite} C. I. Kvande, D. B. Hill, and D. Blume, ``Finite Su-Schrieffer-Heeger chains coupled to a two-level emitter: Hybridization of edge and emitter states,'' \href{https://doi.org/10.1103/PhysRevA.108.023703}{Phys. Rev. A \textbf{108}, 023703 (2023)}.

\bibitem{wang2026boundary} C. Wang, X. Gu, S. Chen, and Y.-x. Liu, ``Topological State Transfer through Effective Boundary-Mode Channels,'' \href{https://doi.org/10.1088/1674-1056/aebba8}{Chin. Phys. B (2026)}.

\bibitem{tian2025universal} T. Tian, Y. Yan, and S. Wang, ``Universal Phase Correction for Quantum State Transfer in One-Dimensional Topological Spin Chains,'' \href{https://doi.org/10.3390/photonics12101022}{Photonics \textbf{12}, 1022 (2025)}.

\end{thebibliography}
\end{document}